\documentclass[sn-mathphys,Numbered]{sn-jnl}
\usepackage{graphicx}
\usepackage{float}
\usepackage{multirow}%
\usepackage{amsmath,amssymb,amsfonts}
\usepackage{amsthm}
\usepackage{mathrsfs}
\usepackage[title]{appendix}
\usepackage{xcolor}
\usepackage{textcomp}
\usepackage{manyfoot}%
\usepackage{booktabs}%
\usepackage{algorithm}
\usepackage{mathtools}
\usepackage{algorithmicx}%
\usepackage{algpseudocode}%
\usepackage{listings}%
\usepackage{lmodern}
\usepackage[capitalize]{cleveref}
\usepackage{anyfontsize}
\usepackage{hyperref}
\usepackage{cleveref}
\usepackage{mathtools}
\usepackage{subcaption}

\begin{document}

\title{Black Hole with Solitonic Dark Matter Core:  Geometry and Observables}

\author[1]{David Senjaya} 
\email{davidsenjaya@protonmail.com} 
\affil[1]{Department of Physics, Faculty of Science, Mahidol University, Bangkok 10400, Thailand}

\maketitle{}

\begin{abstract} 
A dark matter core can modify the geometry of a black hole and leave observable signatures in its strong-gravity environment. In this work, we construct an exact static, spherically symmetric spacetime describing a Schwarzschild black hole with a solitonic core by directly incorporating the SFDM density profile into the Einstein field equations. Using this geometry, we investigate null geodesics to determine the unstable circular photon orbits and the corresponding black hole shadow. The orbital instability is further characterized by the affine-parameter Lyapunov exponent, allowing its connection to the quasinormal-mode spectrum in the eikonal regime to be examined. The dynamics of massive test particles are also explored through rational periodic orbits, revealing how different integer combinations give rise to distinct closed trajectories and zoom--whirl patterns. Their associated gravitational-wave polarizations are subsequently investigated to identify the imprints of the modified orbital dynamics on the waveform profiles. Finally, the thermodynamic properties of the black hole--SFDM system are studied in terms of the Hawking temperature, entropy, heat capacity, and Gibbs free energy. The analysis reveals a nonmonotonic temperature profile, multiple thermodynamic branches, regions of positive heat capacity, and possible continuous phase transitions associated with divergences of the heat capacity.
\end{abstract}

\section{Introduction}\label{sec:intro}
Black holes are generally expected to reside in complex astrophysical environments rather than evolve as isolated objects. In particular, supermassive black holes at the centers of massive galaxies are believed to be surrounded by extended distributions of dark matter (DM), whose gravitational influence can modify the spacetime geometry in their vicinity \cite{Rani:2025esb}. Understanding the interplay between black holes and their surrounding DM environments is therefore essential for obtaining a more realistic description of their gravitational properties. Such environments may leave observable imprints on photon propagation, the dynamics of massive particles, black hole oscillations, and thermodynamic behavior. These questions have become increasingly relevant in light of recent observational advances, particularly the detection of gravitational waves by the LIGO/Virgo collaborations and the imaging of black hole shadows by the Event Horizon Telescope \cite{LIGOScientific:2016vlm,EventHorizonTelescope:2019ggy}. Together, these observations provide new opportunities to investigate strong-field gravity and explore possible deviations from the predictions of isolated black hole solutions.

A broad range of dark matter halo structures has been explored using the double power-law family of density distributions, which provides a flexible analytic framework for modeling both dark matter halos and stellar systems \cite{Zhao1996,Dehnen1993}. This parametrization encompasses several widely studied profiles, including the cuspy Navarro--Frenk--White (NFW) and Dehnen profiles, as well as cored profiles such as the pseudo-isothermal, Plummer, and Burkert distributions \cite{Senjaya_2026_CNFW,Senjaya:2025via,Senjaya:2026qaz,Senjaya:2026bqw,Senjaya:2026asu,Benkrane:2025hpt}. The versatility of these density profiles has made them useful in investigating the influence of different halo structures on black hole spacetimes. However, despite the growing interest in scalar field dark matter, its gravitational effects in black hole environments have received comparatively less attention. One reason is that scalar-field-based halo configurations are often described by density distributions whose analytical structure is more involved than that of conventional phenomenological profiles, making their incorporation into the Einstein field equations and the construction of corresponding spacetime solutions more challenging. Consequently, investigating black holes surrounded by scalar-field dark matter provides an important opportunity to explore the strong-gravity effects of physically motivated halo configurations.

Among the various alternatives to the conventional cold dark matter (CDM) paradigm, ultralight dark matter (ULDM), also known as scalar field dark matter (SFDM), fuzzy dark matter (FDM), or wave dark matter, has attracted considerable interest \cite{21,22,Harko_2011,har11b,Harko}. In this framework, DM is composed of ultralight bosonic particles with masses typically of the order of $10^{-22}\,\mathrm{eV}$. Their exceptionally small masses lead to de Broglie wavelengths that can extend over astrophysical scales, making quantum effects relevant to the formation and evolution of cosmic structures \cite{23}. In contrast to conventional CDM, the wave nature of ULDM suppresses the formation of structures below a characteristic scale through quantum effects associated with the uncertainty principle. This mechanism has consequently been proposed as a possible means of alleviating some of the small-scale tensions of the standard CDM model \cite{22,24}.

A particularly interesting consequence of the wave nature of SFDM is the formation of gravitationally bound, localized structures known as solitonic cores. These configurations arise from the competition between gravitational attraction and quantum pressure, which originates from spatial gradients of the underlying scalar field and counteracts gravitational collapse \cite{25,26}. Solitonic cores are characterized by nearly constant central density distributions, in contrast to the cuspy central profiles commonly found in CDM simulations \cite{24}. This feature has motivated their use in modeling the central regions of DM halos, particularly those associated with dwarf galaxies, and has been proposed as a possible explanation for the core-cusp problem \cite{27}. The structure of SFDM halos can also be influenced by scalar field self-interactions, which introduce additional pressure contributions and may modify the equilibrium configurations of the resulting cores \cite{28,29,30}. Depending on the underlying interactions, these effects can lead to different density distributions and a richer variety of solitonic halo structures \cite{31}.

A useful phenomenological description of these configurations is provided by a generalized solitonic density profile that accommodates different halo structures and possible effects of scalar field self-interactions \cite{137}. In particular, a widely adopted parametrization is given by \cite{Harko}
\begin{equation}
\rho(r)=\rho_0
\left[
1+\left(2^{1/\beta}-1\right)
\left(\frac{r}{r_0}\right)^\alpha
\right]^{-\beta},
\label{rho_soliton}
\end{equation}
where $\rho_0$ denotes the central density, $r_0$ is the characteristic core radius, and $\alpha$ and $\beta$ control the shape and radial falloff of the density distribution. In this work, we focus on the standard solitonic configuration corresponding to $\alpha=2$ and $\beta=8$, which is associated with the non-interacting SFDM limit \cite{125,126}. Accordingly, the density profile becomes
\begin{equation}
\rho(r)=
\frac{\rho_0}{
\left[
1+\left(2^{1/8}-1\right)
\left(\frac{r}{r_0}\right)^2
\right]^8}.
\label{rho}
\end{equation}

In this work, we consider a Schwarzschild black hole embedded in a solitonic SFDM halo described by Eq.~(\ref{rho}). By incorporating the prescribed halo density into the Einstein field equations, we construct the corresponding static, spherically symmetric spacetime. This geometry allows us to examine how the presence of an extended solitonic core modifies the gravitational field of the central black hole. Of particular interest is the dependence of the resulting spacetime properties on the central density and characteristic core radius.

We first investigate the propagation of massless particles and the associated unstable circular photon orbits. These orbits determine the photon sphere, which plays a central role in the formation of the black hole shadow. Beyond its geometrical significance, the instability of circular null geodesics can be characterized by the Lyapunov exponent, which measures the exponential divergence of neighboring trajectories. An important connection exists between this instability and the quasinormal mode (QNM) spectrum in the eikonal regime, where the characteristic oscillation frequencies and damping rates are closely related to the properties of unstable circular photon orbits.

The gravitational influence of the halo also extends to the motion of massive test particles. In this regard, we pay particular attention to rational periodic orbits and their characteristic zoom--whirl behavior. Periodic orbits constitute an important class of relativistic trajectories, providing insight into orbital dynamics and long-term stability, as well as the inspiral evolution of compact binaries relevant to gravitational-wave observations \cite{Levin_2008,Babak:2006uv}. Their classification can be expressed in terms of a rational number $q$ and three integers $(z,w,v)$, where $z$ and $w$ represent the numbers of zoom and whirl cycles, respectively, while $v$ specifies the vertex structure and distinguishes orbits with identical zoom and whirl numbers but different geometrical configurations. For fixed orbital energy and angular momentum, rational values of $q$ identify closed periodic trajectories. We therefore investigate how the solitonic halo modifies the structure and properties of these orbits and examine the corresponding gravitational-wave signals.

In addition to their gravitational and dynamical properties, black holes possess a rich thermodynamic structure. Following the pioneering works of Bekenstein and Hawking, black holes are understood to possess an entropy proportional to the area of their event horizon and a temperature determined by the surface gravity \cite{Hawking:1976de}. These relations form the foundation of black hole thermodynamics and are closely connected to the four laws of black hole mechanics. In the standard four-dimensional framework, stationary black holes are characterized by a small number of macroscopic parameters, most notably their mass $M$, electric charge $Q$, and angular momentum $J$ \cite{Israel:1967wq,Carter:1971zc,Bekenstein:1972tm,Bekenstein:1973ur,Izmailov:2019cqr}.  When a black hole is surrounded by a DM halo, the additional matter contribution modifies the spacetime geometry and consequently affect the horizon structure, surface gravity, and associated thermodynamic stability.

Motivated by these considerations, the present work provides a systematic investigation of the gravitational and thermodynamic properties of a Schwarzschild black hole surrounded by a solitonic SFDM halo. We begin by constructing the corresponding static, spherically symmetric spacetime from the prescribed solitonic density distribution. We then examine the motion of massless particles, determine the properties of unstable circular photon orbits, and investigate the resulting shadow characteristics. The Lyapunov exponent is calculated to quantify the instability of these orbits and explore its connection with the QNM spectrum in the eikonal regime. We further investigate the thermodynamic behavior of the black hole--halo system. In addition, we study the bound motion of massive test particles, with particular emphasis on rational periodic orbits and their characteristic zoom--whirl structures, and analyze the associated gravitational-wave signals. 

\section{Spacetime Geometry}
\label{sec:geometry}
We consider a Schwarzschild black hole surrounded by a solitonic SFDM halo. Assuming a static and spherically symmetric spacetime, the geometry is described by the line element
\begin{equation}
ds^2=-h(r)dt^2+\frac{dr^2}{h(r)}
+r^2d\Omega^2,
\label{metric}
\end{equation}
where
\begin{equation}
d\Omega^2=d\theta^2+\sin^2\theta\,d\phi^2,
\end{equation}
and $h(r)$ is the metric function to be determined. Throughout this work, we adopt the geometrized units $G=c=1$.

The gravitational field is governed by the Einstein field equations,
\begin{equation}
G_{\mu\nu}=8\pi T_{\mu\nu},
\label{EFE}
\end{equation}
where $G_{\mu\nu}=R_{\mu\nu}-\frac{1}{2}Rg_{\mu\nu}$ is the Einstein tensor and $T_{\mu\nu}$ is the energy-momentum tensor of the surrounding matter. For a static and spherically symmetric anisotropic matter distribution, we write
\begin{equation}
T^\mu_{\ \nu}
=\operatorname{diag}(-\rho,p_r,p_t,p_t),
\label{Tmunu}
\end{equation}
where $\rho$, $p_r$, and $p_t$ denote the energy density, radial pressure, and tangential pressure, respectively. For the metric in Eq.~(\ref{metric}), the nonvanishing independent components of the Einstein tensor are
\begin{align}
G^t_{\ t}=G^r_{\ r}
&=\frac{rh'(r)+h(r)-1}{r^2},
\label{Gtt}\\
G^\theta_{\ \theta}=G^\phi_{\ \phi}
&=\frac{1}{2}h''(r)+\frac{h'(r)}{r},
\label{Gtheta}
\end{align}
and the Einstein field equations reduce to
\begin{align}
\frac{rh'(r)+h(r)-1}{r^2}
&=-8\pi\rho(r),
\label{EFEtt}\\
\frac{rh'(r)+h(r)-1}{r^2}
&=8\pi p_r(r),
\label{EFErr}\\
\frac{1}{2}h''(r)+\frac{h'(r)}{r}
&=8\pi p_t(r).
\label{EFEtheta}
\end{align}
The first two equations immediately yield
\begin{equation}
p_r(r)=-\rho(r).
\label{pr_rho}
\end{equation}

We describe the surrounding SFDM halo using the generalized solitonic density profile \eqref{rho}. For the parameter values $\alpha=2$ and $\beta=8$, the density profile takes the form as \eqref{rho}. For convenience, we define
\begin{equation}
\gamma=2^{1/8}-1,
\label{gamma}
\end{equation}
such that the density profile can be expressed more compactly as
\begin{equation}
\rho_{\rm DM}(r)=
\rho_0\left(1+\frac{\gamma r^2}{r_0^2}\right)^{-8}.
\label{rho_compact}
\end{equation}

To construct the corresponding spacetime geometry, we introduce the enclosed mass of the DM halo,
\begin{equation}
M_{\rm DM}(r)=4\pi\int_0^r
\rho_{\rm DM}(r')r'^2\,dr'.
\label{Mdm}
\end{equation}
The temporal component of the Einstein field equations, Eq.~(\ref{EFEtt}), can be rewritten as
\begin{equation}
\frac{d}{dr}\left[r(1-h(r))\right]
=8\pi r^2\rho_{\rm DM}(r).
\label{mass_equation}
\end{equation}
Integrating this equation and identifying the integration constant with the mass of the central black hole, we obtain
\begin{equation}
h(r)=1-\frac{r_s}{r}
-\frac{2M_{\rm DM}(r)}{r},
\label{h_mass}
\end{equation}
where $r_s=2M$ is the Schwarzschild radius of the central black hole.

Substituting Eq.~(\ref{rho_compact}) into Eq.~(\ref{Mdm}), we find
\begin{equation}
M_{\rm DM}(r)=4\pi\rho_0
\int_0^r r'^2
\left(1+\frac{\gamma r'^2}{r_0^2}\right)^{-8}dr'.
\end{equation}
Evaluating the integral in terms of the Gaussian hypergeometric function gives
\begin{equation}
M_{\rm DM}(r)=
\frac{4\pi\rho_0r^3}{3}
{}_2F_1\left(
\frac32,8;\frac52;
-\frac{\gamma r^2}{r_0^2}
\right).
\label{Mdm_exact}
\end{equation}
Therefore, the metric function becomes
\begin{equation}
h(r)=1-\frac{r_s}{r}-\frac{8\pi\rho_0r^2}{3}
{}_2F_1\left(
\frac32,8;\frac52;
-\frac{\gamma r^2}{r_0^2}
\right).
\label{metric_function}
\end{equation}
In the limit $\rho_0\rightarrow0$, the contribution of the DM halo vanishes and the Schwarzschild solution is recovered. The parameters $\rho_0$ and $r_0$ therefore characterize the density normalization and the characteristic spatial scale of the solitonic core, respectively. The event horizon is determined by the largest positive root of
\begin{equation}
h(r_h)=0.
\label{horizon}
\end{equation}

Having obtained the metric function, we can determine the effective matter components associated with the resulting geometry. From Eqs.~(\ref{EFEtt})--(\ref{EFEtheta}), the energy density and pressures are given by
\begin{align}
\rho(r)&=\frac{1-h(r)-rh'(r)}{8\pi r^2},
\label{rhoEinstein}\\
p_r(r)&=\frac{h(r)-1+rh'(r)}{8\pi r^2},
\label{prEinstein}\\
p_t(r)&=\frac{1}{8\pi}
\left[\frac{h''(r)}{2}+\frac{h'(r)}{r}\right].
\label{ptEinstein}
\end{align}
Substituting Eq.~(\ref{metric_function}) into these expressions, we obtain
\begin{gather}
\rho(r)=
\frac{\rho_0}{
\left(1+\dfrac{\gamma r^2}{r_0^2}\right)^8},
\label{rho_result}\\
p_r(r)=
-\frac{\rho_0}{
\left(1+\dfrac{\gamma r^2}{r_0^2}\right)^8},
\label{pr_result}\\
p_t(r)=-
\frac{1}{48}\left[
\frac{3r_s}{\pi r^3}
+\frac{24r_0^{16}
\left(-15\gamma r^2+r_0^2\right)\rho_0}
{\left(\gamma r^2+r_0^2\right)^9}
+8\rho_0
{}_2F_1\left(
\frac32,8;\frac52;
-\frac{\gamma r^2}{r_0^2}
\right)
\right].
\label{pt_result}
\end{gather}

\section{Ray Tracing}
We now examine the propagation of photons in the spacetime generated by the solitonic SFDM halo. The photon trajectories are determined by null geodesics of the metric in Eq.~\eqref{metric_function}, which can be conveniently derived from the geodesic Lagrangian
\begin{align}
\mathcal{L}(x^\alpha,\dot{x}^\alpha)
&=\frac{1}{2}g_{\mu\nu}\dot{x}^\mu\dot{x}^\nu
\nonumber\\
&=\frac{1}{2}\left[
-h(r)\dot{t}^{\,2}
+\frac{\dot{r}^{\,2}}{h(r)}
+r^2\dot{\theta}^{\,2}
+r^2\sin^2\theta\,\dot{\phi}^{\,2}
\right]=0,
\label{Lagrangian}
\end{align}
where an overdot denotes differentiation with respect to an affine parameter along the photon trajectory. The condition $\mathcal{L}=0$ ensures that the geodesics are null.

The time-translation and rotational symmetries of the spacetime give rise to two conserved quantities, namely the photon energy $E$ and angular momentum $L$. These quantities are associated with the Killing vectors $\partial_t$ and $\partial_\phi$, respectively, and are defined by
\begin{gather}
p_t=\frac{\partial\mathcal{L}}{\partial\dot{t}}
=-h(r)\dot{t}=-E,
\label{4}\\
p_\phi=\frac{\partial\mathcal{L}}{\partial\dot{\phi}}
=r^2\sin^2\theta\,\dot{\phi}=L.
\label{5}
\end{gather}
The corresponding first integrals are
\begin{equation}
\dot{t}=\frac{E}{h(r)},
\qquad
\dot{\phi}=\frac{L}{r^2\sin^2\theta}.
\end{equation}

By spherical symmetry, the photon motion can always be restricted to a plane. Without loss of generality, we choose the equatorial plane, $\theta=\pi/2$, so that $\dot{\theta}=0$. In this plane, substituting the conserved quantities into the null condition yields
\begin{align}
\mathcal{L}
&=\frac{1}{2}\left[
-h(r)\dot{t}^{\,2}
+\frac{\dot{r}^{\,2}}{h(r)}
+r^2\dot{\phi}^{\,2}
\right]\nonumber\\
&=\frac{1}{2}\left[
-\frac{E^2}{h(r)}
+\frac{\dot{r}^{\,2}}{h(r)}
+\frac{L^2}{r^2}
\right]=0.
\label{Lplane}
\end{align}
Multiplying this expression by $2h(r)$ gives the radial equation of motion,
\begin{equation}
\dot{r}^{\,2}+\frac{L^2h(r)}{r^2}=E^2.
\label{radial_equation}
\end{equation}
This equation takes the form of a one-dimensional energy equation,
\begin{equation}
\dot{r}^{\,2}+V_{\rm eff}(r)=E^2,
\qquad
V_{\rm eff}(r)=\frac{L^2h(r)}{r^2},
\label{effective_potential}
\end{equation}
where $V_{\rm eff}(r)$ is the effective radial potential governing photon motion.

To characterize the photon trajectories, it is useful to introduce the impact parameter $b=L/E$, which measures the ratio of the photon's angular momentum to its energy. In terms of this parameter, the effective potential normalized by $E^2$ can be written as
\begin{align}
\frac{V_{\rm eff}(r)}{E^2}
&=\frac{b^2h(r)}{r^2}\nonumber\\
&=\frac{b^2}{r^2}\left[
1-\frac{r_s}{r}
-\frac{8\pi\rho_0r^2}{3}
{}_2F_1\left(
\frac32,8;\frac52;
-\frac{\gamma r^2}{r_0^2}
\right)
\right].
\label{normalized_potential}
\end{align}

Alternatively, substituting the metric function directly into Eq.~\eqref{effective_potential}, we obtain
\begin{align}
V_{\rm eff}(r)
={}&\frac{L^2(r-r_s)}{r^3}
-\frac{8\pi L^2\rho_0}{3}
{}_2F_1\left(
\frac32,8;\frac52;
-\frac{\gamma r^2}{r_0^2}
\right).
\label{effective_potential_explicit}
\end{align}

A circular photon orbit at $r=r_c$ is characterized by vanishing radial velocity and an extremum of the effective potential. Accordingly, the conditions for such an orbit are
\begin{equation}
\left.\dot{r}\right|_{r=r_c}=0,
\qquad
\left.\frac{dV_{\rm eff}}{dr}\right|_{r=r_c}=0.
\label{circular_conditions}
\end{equation}

The first condition, together with Eq.~\eqref{effective_potential}, gives
\begin{equation}
\frac{V_{\rm eff}(r_c)}{E^2}=1.
\label{new2}
\end{equation}

The second condition can be evaluated by differentiating the effective potential with respect to the radial coordinate, yielding
\begin{align}
V_{\rm eff}'(r_c)
&=L^2\left.
\frac{d}{dr}\left[\frac{h(r)}{r^2}\right]
\right|_{r=r_c}\nonumber\\
&=L^2\left[
\frac{h'(r_c)}{r_c^2}
-\frac{2h(r_c)}{r_c^3}
\right]=0.
\end{align}

For a photon with nonzero angular momentum, $L\neq0$, this condition can be simplified by multiplying both sides by $r_c^3/L^2$. Consequently, the radius of a circular photon orbit is determined by
\begin{equation}
r_ch'(r_c)-2h(r_c)=0.
\label{photon_sphere_condition}
\end{equation}

The circular orbit is unstable when the effective potential has a local maximum, which requires
\begin{equation}
V_{\rm eff}''(r_c)<0.
\end{equation}

\begin{figure}[htbp]
    \centering
    \includegraphics[scale=0.9]{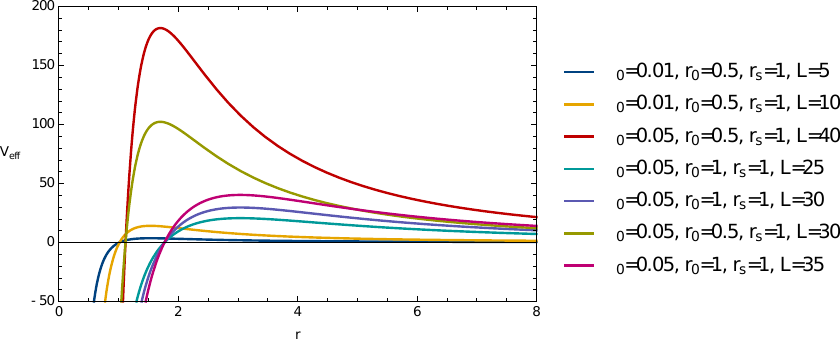}
    \caption{Effective potential for photons propagating around a Schwarzschild black hole surrounded by a solitonic SFDM halo, for different values of the halo parameters and photon angular momentum.}
    \label{1}
\end{figure}

Figure~\ref{1} shows the effective potential for photons propagating in the Schwarzschild black hole spacetime surrounded by a solitonic SFDM halo. The profiles illustrate its dependence on the central density $\rho_0$, the characteristic core radius $r_0$, and the photon angular momentum $L$. The maximum of each potential profile corresponds to the unstable circular photon orbit. Changes in the halo parameters modify both the height and radial position of this maximum, thereby altering the location of the photon sphere. 

Having established the conditions for circular photon orbits, we now turn to the spatial trajectories of photons. Combining the radial equation of motion in Eq.~\eqref{effective_potential} with the angular equation $\dot{\phi}=L/r^2$, and using $\dot{r}=(dr/d\phi)\dot{\phi}$, we obtain
\begin{align}
\left(\frac{dr}{d\phi}\right)^2
&=\frac{r^4}{L^2}
\left[E^2-\frac{L^2}{r^2}h(r)\right]
\nonumber\\
&=\frac{r^4}{b^2}-r^2h(r),
\label{photon_trajectory}
\end{align}
where $b=L/E$ is the impact parameter. Substituting the metric function from Eq.~\eqref{metric_function}, we find
\begin{align}
\left(\frac{dr}{d\phi}\right)^2
={}&\frac{r^4}{b^2}
-r^2\left[
1-\frac{r_s}{r}
-\frac{8\pi\rho_0r^2}{3}
{}_2F_1\left(
\frac32,8;\frac52;
-\frac{\gamma r^2}{r_0^2}
\right)
\right].
\label{photon_trajectory_explicit}
\end{align}

The resulting trajectories are determined by the impact parameter $b$. In particular, the critical value $b=b_c$ corresponds to a photon trajectory that asymptotically approaches the unstable circular orbit at $r=r_c$. This critical trajectory separates photons captured by the black hole from those that are scattered back toward the asymptotic region. For $b<b_c$, photons are captured by the black hole, whereas for $b>b_c$, they encounter a radial turning point and return outward, provided the trajectories are accessible from the observer's location.

\subsection{Black Hole Shadow}
The boundary of the black hole shadow is determined by the unstable circular photon orbit, also known as the photon sphere. From the radial equation of motion in Eq.~\eqref{photon_trajectory}, a circular photon orbit at $r=r_c$ requires the radial velocity and its radial derivative to vanish. These conditions lead to
\begin{equation}
\frac{r_c^2}{b_c^2h(r_c)}=1,
\qquad
\left.\frac{d}{dr}\left(\frac{r^2}{h(r)}\right)\right|_{r=r_c}=0,
\end{equation}
where $b_c$ is the critical impact parameter. The second condition gives the photon sphere equation \eqref{photon_sphere_condition}, which determines the radius of the unstable circular photon orbit. The corresponding critical impact parameter is
\begin{equation}
b_c=\frac{r_c}{\sqrt{h(r_c)}}.
\end{equation}

For the solitonic SFDM halo, substituting the metric function into Eq.~\eqref{photon_sphere_condition} yields the following equation for the photon sphere radius
\begin{align}
2r_c-3r_s
+\frac{8\pi r_c^3\rho_0}
{\left(1+\gamma r_c^2/r_0^2\right)^8}
-8\pi r_c^3\rho_0
{}_2F_1\left(
\frac32,8;\frac52;
-\frac{\gamma r_c^2}{r_0^2}
\right)=0,
\label{photonsphere_exact}
\end{align}

In the weak-halo regime, we expand this equation to first order in the central density $\rho_0$ and consider the small-$r_0$ limit. Retaining the leading nonvanishing contribution, we obtain
\begin{equation}
2r_c-3r_s-
\frac{99\pi^2r_0^3\rho_0}{512\gamma^{3/2}}=0.
\label{photonsphere_approx_eq}
\end{equation}

For low density and short enough $r_0$, the linearized solution is
\begin{equation}
r_c\approx
\frac{3}{2}r_s+
\frac{99\pi^2r_0^3\rho_0}{1024\gamma^{3/2}}.
\label{rps_approx}
\end{equation}
The first term reproduces the Schwarzschild photon sphere radius, while the second term describes the leading correction induced by the solitonic SFDM halo.

The shadow radius can be determined from the critical impact parameter and the angle subtended by the shadow as measured by a static observer. Consider an observer located at $r=r_o$, whose four-velocity is $u^\mu=(u^t,0,0,0)$. The normalization condition $u^\mu u_\mu=-1$, together with $g_{tt}=-h(r_o)$, gives
\begin{equation}
-h(r_o)(u^t)^2=-1,
\end{equation}
and consequently
\begin{equation}
u^\mu=\left(\frac{1}{\sqrt{h(r_o)}},0,0,0\right).
\end{equation}

The photon energy measured by this observer is obtained by projecting its four-momentum onto the observer's four-velocity, $E_{\rm loc}=-p_\mu u^\mu$. Since $p_t=-E$ is the conserved energy, we obtain
\begin{equation}
E_{\rm loc}=-p_tu^t
=\frac{E}{\sqrt{h(r_o)}}.
\end{equation}

The conserved angular momentum is $p_\phi=L$. The null condition $p^\mu p_\mu=0$, evaluated in the equatorial plane, reads
\begin{equation}
-\frac{E^2}{h(r)}
+h(r)p_r^2
+\frac{L^2}{r^2}=0.
\end{equation}
At the observer's position $r=r_o$, this relation can be expressed in terms of the locally measured radial and azimuthal momentum components as
\begin{equation}
E_{\rm loc}^2
=\left(p_{\rm loc}^{r}\right)^2
+\left(p_{\rm loc}^{\phi}\right)^2,
\end{equation}
where $p_{\rm loc}^{r}=\sqrt{h(r_o)}\,p_r$ and $p_{\rm loc}^{\phi}=L/r_o$. The latter follows from the relation between the conserved angular momentum $p_\phi=L$ and the locally measured azimuthal momentum. Thus, the angle $\alpha$ between the photon propagation direction and the radial direction, as measured by the static observer, satisfies
\begin{equation}
\sin\alpha
=\frac{p_{\rm loc}^{\phi}}{E_{\rm loc}}
=\frac{b\sqrt{h(r_o)}}{r_o},
\end{equation}
where $b=L/E$ is the impact parameter. At the shadow boundary, the impact parameter takes its critical value, $b=b_c$, which separates photon trajectories captured by the black hole from those that escape. Substituting this value into the above relation gives
\begin{equation}
r_o\sin\alpha_{\rm sh}
=b_c\sqrt{h(r_o)},
\end{equation}
where $\alpha_{\rm sh}$ is the angular radius of the shadow. Hence, the radius of the dark region in the observer's image plane is
\begin{equation}
R_{\rm sh}=r_o\sin\alpha_{\rm sh}
=b_c\sqrt{h(r_o)}.
\end{equation}

For an observer located at spatial infinity, the shadow radius follows by taking the limit $r_o\rightarrow\infty$. Since the solitonic SFDM density profile decreases sufficiently rapidly at large radii, the metric function approaches unity, $h(\infty)=1$. Consequently, the shadow radius measured by a distant observer is equal to the critical impact parameter,
\begin{equation}
R_{\rm sh}
=b_c
=r_c\sqrt{\frac{1}{h(r_c)}},
\label{shadowradius}
\end{equation}
where we have used $b_c=r_c/\sqrt{h(r_c)}$. 

In the weak-halo regime, substituting the perturbative photon sphere radius from Eq.~\eqref{rps_approx} into Eq.~\eqref{shadowradius} and expanding to first order in $\rho_0$, we obtain
\begin{equation}
R_{\rm sh}\approx
\frac{3\sqrt{3}}{2}r_s
+\frac{99\sqrt{3}\pi^2r_0^3\rho_0}
{1024\gamma^{3/2}}.
\label{shadow_approx}
\end{equation}
The first term is the Schwarzschild shadow radius, whereas the second term represents the leading contribution from the solitonic SFDM halo. In particular, the correction is positive for $\rho_0>0$, indicating an enlargement of the shadow radius in this perturbative regime.

\begin{figure}[htbp]
    \centering
    \includegraphics[scale=1]{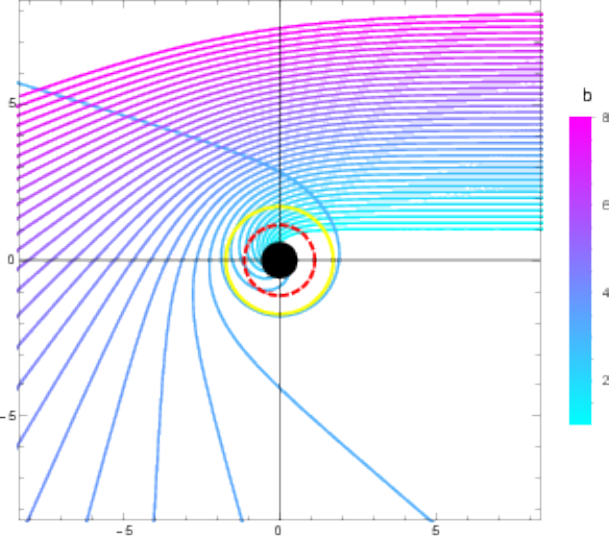}
    \caption{Representative photon trajectories around a Schwarzschild black hole surrounded by a solitonic SFDM halo. The parameters are $r_s=1$, $r_0=0.5$, and $\rho_0=0.0533$.}
    \label{lt}
\end{figure}

We now illustrate the effects of the solitonic SFDM halo on photon propagation by considering representative trajectories around the black hole. Figure~\ref{lt} illustrates representative photon trajectories around a Schwarzschild black hole surrounded by a solitonic SFDM halo. The central black disk represents the black-hole region, while the red dashed circle marks the event horizon at $r_H=1.13025$. The yellow circle indicates the unstable circular photon orbit at $r_c=1.71858$. The trajectories are shown for different impact parameters, with the color gradient representing increasing values of $b$. The critical impact parameter for this configuration is $b_c=2.99434$, which separates captured photon trajectories from scattered ones. Photons with $b<b_c$ are captured by the black hole and cross the event horizon, whereas those with $b>b_c$ are deflected by the gravitational field and return toward the outer region. At the critical impact parameter, $b=b_c$, the photon trajectory asymptotically approaches the unstable circular photon orbit at $r=r_c$, undergoing an increasingly large angular deflection.

\begin{figure}[H]
    \centering
    \includegraphics[scale=0.52]{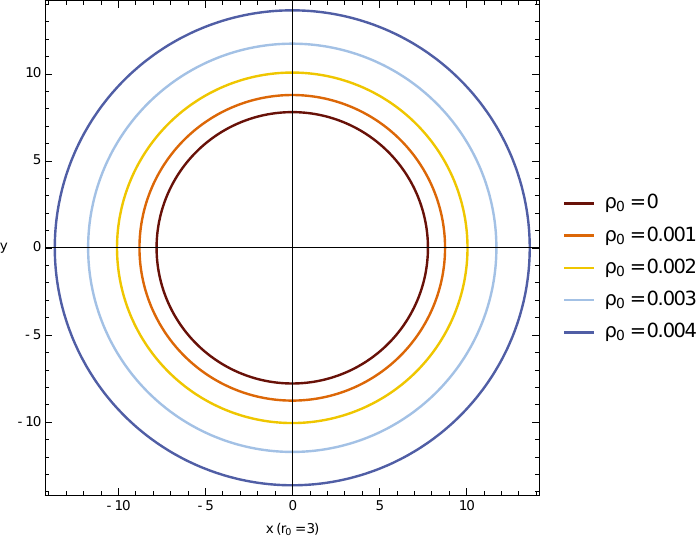}
    \includegraphics[scale=0.52]{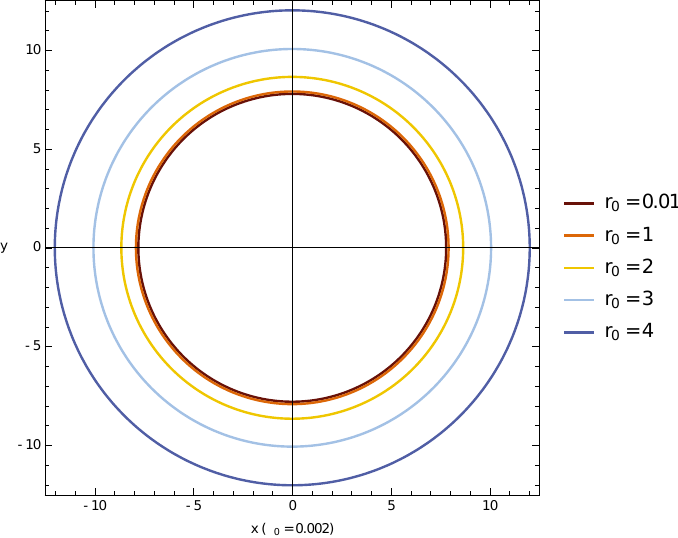}\\
    \caption{Shadow radius of a Schwarzschild black hole surrounded by a solitonic SFDM halo for different values of the halo parameters $\rho_0$ and $r_0$, with $r_s=1$.}
    \label{R}
\end{figure}

We further examine how the halo parameters affect the size of the black hole shadow. Figure~\ref{R} illustrates the dependence of the black hole shadow radius $R_{\rm sh}$ on the parameters of the solitonic SFDM halo, with the Schwarzschild radius fixed at $r_s=1$. The left panel shows the variation of the shadow radius with the central density $\rho_0$ for a fixed characteristic scale $r_0=3$. The curves demonstrate that the shadow radius increases as the central density increases. The right panel displays the dependence of $R_{\rm sh}$ on the characteristic scale $r_0$ for a fixed central density $\rho_0=0.002$. A similar increasing behavior is observed as $r_0$ grows. These results indicate that both the density normalization and the characteristic core scale of the solitonic SFDM halo contribute to enlarging the black hole shadow.

\section{Orbit Stability and Lyapunov Exponent}
The stability of circular photon orbits can be investigated by examining the response of the radial motion to small perturbations around the circular orbit. As established in the previous section, the photon sphere radius $r_c$ is determined by the circular-orbit conditions
\begin{equation}
\dot{r}=0,
\qquad
V_{\rm eff}(r_c)=E^2,
\qquad
V_{\rm eff}'(r_c)=0,
\end{equation}
where $V_{\rm eff}(r)=L^2h(r)/r^2$. The instability of the photon sphere is associated with the fact that the effective potential has a local maximum at $r=r_c$. To quantify this instability, we introduce the Lyapunov exponent, which characterizes the exponential rate at which a small radial displacement grows or decays along the photon trajectory.

The photon dynamics can be described using the Hamiltonian associated with the Lagrangian in Eq.~\eqref{Lplane}. Restricting the motion to the equatorial plane, $\theta=\pi/2$, the Hamiltonian is given by
\begin{align}
H=\mathcal{L}
&=\frac{1}{2}\left[
-\frac{E^2}{h(r)}
+h(r)p_r^2
+\frac{L^2}{r^2}
\right]
\nonumber\\
&=\frac{1}{2}g^{\mu\nu}p_\mu p_\nu,
\label{Hamiltonian}
\end{align}
where $p_r$ is the radial canonical momentum. The null condition requires $H=0$.

The Hamilton equations governing the radial motion are
\begin{equation}
\dot{r}=\frac{\partial H}{\partial p_r}
=h(r)p_r,
\label{Hamilton_r}
\end{equation}
and
\begin{align}
\dot{p}_r
&=-\frac{\partial H}{\partial r}
\nonumber\\
&=-\frac{1}{2}\left[
\frac{E^2h'(r)}{h^2(r)}
+h'(r)p_r^2
-\frac{2L^2}{r^3}
\right].
\label{Hamilton_pr}
\end{align}
These equations describe the radial dynamics in phase space, with $r$ and $p_r$ as the canonical variables.

To examine the stability of the circular orbit, we introduce small radial perturbations around the circular solution,
\begin{equation}
r=r_c+\delta r,
\qquad
p_r=\delta p_r,
\label{radial_perturbations}
\end{equation}
where $|\delta r|\ll r_c$ and $|\delta p_r|$ is sufficiently small. Substituting these expressions into Eq.~\eqref{Hamilton_r} and retaining terms linear in the perturbations gives
\begin{equation}
\delta\dot r=h(r_c)\delta p_r.
\label{linear_r}
\end{equation}

Similarly, expanding Eq.~\eqref{Hamilton_pr} around the circular orbit yields
\begin{equation}
\delta\dot p_r
=-\frac{1}{2}
\left.
\frac{d^2}{dr^2}
\left(-\frac{E^2}{h(r)}+\frac{L^2}{r^2}\right)
\right|_{r=r_c}
\delta r.
\label{linear_pr_intermediate}
\end{equation}

The expression inside the derivative can be related directly to the effective potential since
\begin{equation}
-\frac{E^2}{h(r)}+\frac{L^2}{r^2}
=\frac{V_{\rm eff}(r)-E^2}{h(r)},
\end{equation}
and at the circular orbit, $V_{\rm eff}(r_c)=E^2$ and $V_{\rm eff}'(r_c)=0$. Therefore, the second derivative of this expression evaluated at $r_c$ is
\begin{equation}
\left.
\frac{d^2}{dr^2}
\left(-\frac{E^2}{h(r)}+\frac{L^2}{r^2}\right)
\right|_{r=r_c}
=\frac{V_{\rm eff}''(r_c)}{h(r_c)},
\end{equation}
and the linearized radial momentum equation becomes
\begin{equation}
\delta\dot p_r
=-\frac{V_{\rm eff}''(r_c)}
{2h(r_c)}\delta r.
\label{linear_pr}
\end{equation}

Combining Eqs.~\eqref{linear_r} and \eqref{linear_pr}, the perturbation equations can be written as
\begin{equation}
\frac{d}{d\lambda}
\begin{pmatrix}
\delta r\\
\delta p_r
\end{pmatrix}
=
\begin{pmatrix}
0 & h(r_c)\\
-\dfrac{V_{\rm eff}''(r_c)}{2h(r_c)} & 0
\end{pmatrix}
\begin{pmatrix}
\delta r\\
\delta p_r
\end{pmatrix},
\label{stability_matrix}
\end{equation}
where $\lambda$ is the affine parameter along the photon trajectory. The eigenvalues of the stability matrix are obtained from
\begin{equation}
\det
\left[
\begin{pmatrix}
0 & h(r_c)\\
-\dfrac{V_{\rm eff}''(r_c)}{2h(r_c)} & 0
\end{pmatrix}
-\Lambda I
\right]=0.
\end{equation}

Evaluating the determinant gives
\begin{equation}
\Lambda^2=-\frac{V_{\rm eff}''(r_c)}{2}.
\label{Lyapunov_affine}
\end{equation}

The corresponding radial perturbation therefore satisfies
\begin{equation}
\delta\ddot r=\Lambda^2\delta r,
\end{equation}
where the dots denote derivatives with respect to the affine parameter. For $\Lambda^2>0$, the solutions contain exponentially growing and decaying modes, $\delta r\propto e^{\pm\Lambda\lambda}$. For $\Lambda^2<0$, the perturbations are oscillatory, while $\Lambda^2=0$ corresponds to a marginal case for which the linearized analysis does not determine the stability.

For the effective potential in Eq.~\eqref{effective_potential}, Eq.~\eqref{Lyapunov_affine} can be expressed in terms of the metric function as
\begin{align}
\frac{\Lambda^2}{L^2}
&=-\frac{1}{2}
\left.
\frac{d^2}{dr^2}
\left(\frac{h(r)}{r^2}\right)
\right|_{r=r_c}
\nonumber\\
&=
-\frac{h''(r_c)}{2r_c^2}
+\frac{2h'(r_c)}{r_c^3}
-\frac{3h(r_c)}{r_c^4}.
\label{Lyapunov_expression}
\end{align}

The sign of $\Lambda^2$ is determined by the curvature of the effective potential at the circular orbit: a local maximum, $V_{\rm eff}''(r_c)<0$, gives $\Lambda^2>0$ and an unstable orbit, whereas a local minimum, $V_{\rm eff}''(r_c)>0$, gives $\Lambda^2<0$ and a stable orbit.

For the solitonic SFDM metric with $r_s=1$, the Lyapunov quantity can be evaluated explicitly. We obtain
\begin{align}
\Lambda^2
=\frac{6}{r^5}-\frac{3}{r^4}
-\frac{16\pi\rho_0}
{r^2\left(1+\dfrac{\gamma r^2}{r_0^2}\right)^8}
-\frac{64\gamma\pi r_0^{16}\rho_0}
{(\gamma r^2+r_0^2)^9}
+\frac{16\pi\rho_0}{r^2}
{}_2F_1\left(
\frac32,8;\frac52;
-\frac{\gamma r^2}{r_0^2}
\right).
\label{Lyapunov_explicit}
\end{align}
Here, the radial coordinate is evaluated at the circular photon orbit, $r=r_c$, when determining the instability of the photon sphere.

\begin{figure}[h]
    \centering
    \includegraphics[scale=1]{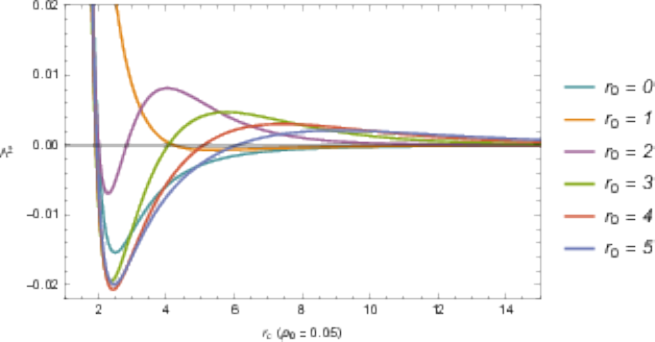}
    \caption{The Lyapunov quantity $\Lambda^2$ as a function of the radial coordinate $r_c$ for different values of the characteristic scale $r_0$ of the solitonic SFDM halo. The central density is fixed at $\rho_0=0.005$, and the curves correspond to $r_0=0,1,2,3,4,$ and $5$.}
    \label{LE}
\end{figure}

Figure~\ref{LE} presents the radial dependence of the Lyapunov quantity $\Lambda^2$ for different characteristic scales $r_0$ of the solitonic SFDM halo, with the central density fixed at $\rho_0=0.005$ and $L=1$. The curves develop negative wells whose depths and radial positions depend on $r_0$. As the characteristic scale varies, the location and magnitude of the minimum change.

\section{Eikonal Quasinormal Modes}
Quasinormal modes (QNMs) characterize the dynamical response of a black hole to external perturbations and provide valuable insight into the stability and geometry of the underlying spacetime. When a black hole is disturbed, the resulting perturbation undergoes a series of damped oscillations before eventually decaying. These oscillations are described by complex frequencies, whose real and imaginary parts determine, respectively, the oscillation frequency and the damping rate. Since the QNM spectrum is governed by the effective potential experienced by the propagating field, it is sensitive to both the black hole geometry and its surrounding matter distribution. In particular, the presence of a dark matter halo can modify the effective potential and thereby produce characteristic corrections to the QNM frequencies.

Here, we investigate the eikonal QNM spectrum associated with massless scalar perturbations propagating in the spacetime of a Schwarzschild black hole surrounded by a solitonic scalar field dark matter (SFDM) halo. The scalar field dynamics are governed by the covariant Klein--Gordon equation,
\begin{equation}
\left[
\frac{1}{\sqrt{-g}}
\partial_\mu
\left(
\sqrt{-g}\,g^{\mu\nu}\partial_\nu
\right)
-m^2
\right]\psi=0,
\label{KG}
\end{equation}
where $m$ is the scalar field mass and $g$ denotes the determinant of the metric tensor. Taking advantage of the static and spherically symmetric nature of the background, we separate the scalar field into temporal, radial, and angular components as
\begin{equation}
\psi(t,r,\theta,\phi)
=e^{-i\omega t}R(r)Y_l^{m_l}(\theta,\phi),
\end{equation}
where $Y_l^{m_l}(\theta,\phi)$ are the spherical harmonics, with $l$ and $m_l$ denoting the angular multipole and azimuthal quantum numbers, respectively. Using
\begin{equation}
\Delta_{S^2}Y_l^{m_l}
=-l(l+1)Y_l^{m_l},
\end{equation}
and substituting the separation ansatz into Eq.~\eqref{KG}, we obtain the radial equation
\begin{equation}
\frac{d}{dr}
\left[
h(r)r^2\frac{dR(r)}{dr}
\right]
+
\left[
\frac{\omega^2r^2}{h(r)}
-l(l+1)-m^2r^2
\right]R(r)=0.
\label{radial}
\end{equation}

For the remainder of this analysis, we consider a massless scalar field by setting $m=0$. To cast the radial equation into a form suitable for studying wave propagation and scattering, we introduce the tortoise coordinate $r^*$, defined by
\begin{equation}
\frac{dr^*}{dr}=\frac{1}{h(r)},
\label{tortoise}
\end{equation}
together with the following redefinition of the radial function
\begin{equation}
R(r)=\frac{\mathcal{R}(r^*)}{r}.
\label{radial_redefinition}
\end{equation}
With these transformations, Eq.~\eqref{radial} takes the familiar Schr\"odinger-like form
\begin{equation}
\frac{d^2\mathcal{R}}{dr^{*2}}
+\left[\omega^2-V(r)\right]\mathcal{R}=0,
\label{schrodinger}
\end{equation}
where the effective potential is given by
\begin{equation}
V(r)=\frac{h(r)}{r^2}
\left[l(l+1)+rh'(r)\right].
\label{scalar_potential}
\end{equation}

Equation~\eqref{scalar_potential} shows that the scalar field effective potential consists of an angular momentum barrier and a contribution determined by the radial variation of the metric function. The former controls the leading behavior in the large-$l$ regime, whereas the latter encodes additional information about the gravitational background and the surrounding SFDM halo. This distinction makes the eikonal limit particularly useful for connecting scalar field oscillations with the properties of circular null geodesics.

In the eikonal regime, $l\gg1$, the angular momentum term dominates Eq.~\eqref{scalar_potential}, and the potential reduces to
\begin{equation}
V(r)\approx l^2\frac{h(r)}{r^2}.
\label{eikonal_potential}
\end{equation}
On the other hand, the effective potential governing null geodesics is given by Eq.~\eqref{effective_potential}. The two potentials are therefore proportional at leading order
\begin{equation}
V(r)\approx\frac{l^2}{L^2}V_{\rm eff}(r).
\label{potential_relation}
\end{equation}

This leading-order correspondence establishes a direct connection between the propagation of high-frequency scalar perturbations and the dynamics of null geodesics. In particular, the maximum of the scalar effective potential is located approximately at the unstable circular photon orbit, $r=r_c$, determined by Eq.~\eqref{photon_sphere_condition}. Thus, the photon sphere provides the relevant characteristic radius for determining the oscillation and damping properties of eikonal QNMs.

To determine the complex QNM frequencies, we adopt the leading-order WKB approximation introduced by Schutz and Will \cite{Schutz:1985km}. In this approach, the effective potential is approximated near its maximum, and the QNM frequencies are obtained by imposing the appropriate WKB quantization condition. Defining
\begin{equation}
W(r)=\omega^2-V(r),
\end{equation}
the first-order WKB condition is
\begin{equation}
\frac{W(r_{\rm peak})}
{\sqrt{2W^{(2)}(r_{\rm peak})}}
=-i\left(n+\frac{1}{2}\right),
\label{WKB1}
\end{equation}
where $n=0,1,2,\ldots$ is the overtone number, $r_{\rm peak}$ denotes the position of the minimum of $W(r)$, and
\begin{equation}
W^{(2)}(r_{\rm peak})
=
\left.
\frac{d^2W}{d{r^*}^2}
\right|_{r=r_{\rm peak}}.
\end{equation}

Because $W=\omega^2-V$, its minimum coincides with the maximum of the scalar effective potential. Moreover, in the eikonal limit, this maximum approaches the unstable circular photon orbit. We may therefore identify
\begin{equation}
r_{\rm peak}\approx r_c.
\end{equation}

Applying the WKB condition in Eq.~\eqref{WKB1} and evaluating the potential at the photon sphere, we obtain the leading-order expression for the complex QNM frequency
\begin{equation}
\omega_{\rm QNM}
\approx
\sqrt{V(r_c)}
-i\left(n+\frac{1}{2}\right)
\sqrt{
-\frac{1}{2V(r_c)}
\left.
\frac{d^2V}{d{r^*}^2}
\right|_{r=r_c}
}.
\label{qnm_wkb}
\end{equation}

Substituting the eikonal relation \eqref{potential_relation} into Eq.~\eqref{qnm_wkb} gives
\begin{equation}
\omega_{\rm QNM}
\approx
\frac{l}{|L|}\sqrt{V_{\rm eff}(r_c)}
-i\left(n+\frac{1}{2}\right)
\sqrt{
-\frac{1}{2V_{\rm eff}(r_c)}
\left.
\frac{d^2V_{\rm eff}}{d{r^*}^2}
\right|_{r=r_c}
},
\label{qnm_wkb2}
\end{equation}
where we have taken $L>0$. For convenience, the second derivative with respect to the tortoise coordinate can be rewritten in terms of the radial coordinate as
\begin{equation}
\frac{d^2V_{\rm eff}}{d{r^*}^2}
=h(r)\frac{d}{dr}
\left[
h(r)\frac{dV_{\rm eff}}{dr}
\right].
\end{equation}

At the photon sphere, the circular-orbit condition implies $V_{\rm eff}'(r_c)=0$, and hence
\begin{equation}
\left.
\frac{d^2V_{\rm eff}}{d{r^*}^2}
\right|_{r=r_c}
=h^2(r_c)V_{\rm eff}''(r_c).
\end{equation}
Consequently, the eikonal QNM frequency can be expressed entirely in terms of the effective potential and its radial derivatives evaluated at the photon sphere
\begin{equation}
\omega_{\rm QNM}
\approx
\frac{l}{|L|}\sqrt{V_{\rm eff}(r_c)}
-i\left(n+\frac{1}{2}\right)
\sqrt{
-\frac{h^2(r_c)V_{\rm eff}''(r_c)}
{2V_{\rm eff}(r_c)}
}.
\label{qnm_wkb3}
\end{equation}

The imaginary part of Eq.~\eqref{qnm_wkb3} is governed by the instability of the circular photon orbit. This provides a direct link between the damping of scalar perturbations and the Lyapunov exponent characterizing the orbital instability. As derived in the previous section, the affine-parameter Lyapunov exponent is defined by Eq.~\eqref{Lyapunov_affine}. Furthermore, the circular photon orbit satisfies
\begin{equation}
E^2=V_{\rm eff}(r_c)
=\frac{L^2h(r_c)}{r_c^2}.
\end{equation}
Using this relation, the damping term can be recast in terms of the affine-parameter Lyapunov exponent, yielding
\begin{equation}
\omega_{\rm QNM}
\approx
\frac{l}{|L|}\sqrt{V_{\rm eff}(r_c)}
-i\left(n+\frac{1}{2}\right)
\frac{r_c^2\sqrt{V_{\rm eff}(r_c)}}{L^2}\Lambda.
\label{qnm_lyapunov}
\end{equation}
This expression makes explicit that the imaginary part of the eikonal QNM spectrum is determined by the instability timescale of the corresponding circular photon orbit. The real part, in contrast, is controlled by the orbital frequency through the value of the effective potential at the photon sphere.

We now evaluate these quantities for the Schwarzschild black hole surrounded by the solitonic SFDM halo. In the weak-halo regime, the photon sphere radius is obtained perturbatively as \eqref{rps_approx}. Substituting this perturbative photon sphere radius into the affine-parameter Lyapunov exponent and retaining the terms obtained from the expansion in $r_0$ and $\rho_0$, we find
\begin{equation}
\Lambda
\approx
\frac{L}{576r_s^3}
\left(
256r_s
-\frac{33\pi^2r_0^3\rho_0}{\gamma^{3/2}}
\right).
\label{Lyapunov_soliton}
\end{equation}
The SFDM halo therefore modifies the instability of the circular photon orbit. For positive $\rho_0$ and $r_0$, the correction reduces the affine-parameter Lyapunov exponent relative to its Schwarzschild value, indicating a weaker orbital instability within the perturbative regime.

The real part of the QNM frequency is obtained from the first term in Eq.~\eqref{qnm_lyapunov}. Employing the same perturbative expansion, we arrive at
\begin{equation}
\operatorname{Re}(\omega_{\rm QNM})
\approx
\frac{l}{768\sqrt{3}\,r_s^2}
\left(
512r_s
-\frac{33\pi^2r_0^3\rho_0}{\gamma^{3/2}}
\right).
\label{ReOmega_soliton}
\end{equation}

The corresponding imaginary part, which determines the damping rate of the scalar perturbation, is given by
\begin{equation}
\operatorname{Im}(\omega_{\rm QNM})
\approx
-\left(n+\frac{1}{2}\right)
\frac{1}{768\sqrt{3}\,r_s^2}
\left(
512r_s
-\frac{33\pi^2r_0^3\rho_0}{\gamma^{3/2}}
\right).
\label{ImOmega_soliton}
\end{equation}

Combining the real and imaginary contributions, we obtain the final expression for the eikonal QNM frequencies in the solitonic SFDM background
\begin{equation}
\omega_{\rm QNM}
\approx
\frac{1}{768\sqrt{3}\,r_s^2}
\left(
512r_s
-\frac{33\pi^2r_0^3\rho_0}{\gamma^{3/2}}
\right)
\left[
l-i\left(n+\frac{1}{2}\right)
\right].
\label{QNM_soliton_final}
\end{equation}

As a consistency check, we recover the Schwarzschild result in the absence of the SFDM halo. Taking the limit $\rho_0\to0$ in Eq.~\eqref{QNM_soliton_final}, we obtain
\begin{equation}
\omega_{\rm QNM}^{\rm Sch}
\approx
\frac{2}{3\sqrt{3}\,r_s}
\left[
l-i\left(n+\frac{1}{2}\right)
\right],
\end{equation}
which is the expected leading-order eikonal spectrum for a Schwarzschild black hole.

The resulting spectrum reveals how the solitonic SFDM environment affects both the oscillatory and dissipative properties of scalar perturbations. For $\rho_0\geq0$, the halo correction lowers the real part of the QNM frequency and decreases the magnitude of its imaginary part relative to the corresponding Schwarzschild values. The presence of the halo therefore shifts the oscillation frequency downward while reducing the damping rate, resulting in longer-lived scalar perturbations. Both effects become more pronounced as the combination $\rho_0r_0^3$ increases, provided that the parameters remain within the regime of validity of the perturbative expansion.

\section{Black Hole Chemistry}
In this section, we investigate the thermodynamic properties and phase structure of a Schwarzschild black hole surrounded by a solitonic SFDM halo. In particular, we examine how the central density and characteristic length scale of the halo affect the Hawking temperature, heat capacity, and Gibbs free energy. We also explore the phase transitions associated with the nonmonotonic behavior of the temperature and the resulting multibranch thermodynamic structure.

The event horizon radius, $r_H$, is determined by
\begin{equation}
h(r_H)=0,
\end{equation}
which is equivalent to $g_{tt}(r_H)=0$. Using the metric function of the solitonic SFDM spacetime and solving the horizon condition for the black hole mass, we obtain
\begin{equation}
M(r_H)=
\frac{r_H}{2}
-\frac{4\pi\rho_0r_H^3}{3}
{}_2F_1\left(
\frac{3}{2},8;\frac{5}{2};
-\frac{\gamma r_H^2}{r_0^2}
\right),
\label{mass}
\end{equation}
where $\gamma=2^{1/8}-1$, $\rho_0$ is the central density of the halo, and $r_0$ denotes its characteristic length scale.

For fixed halo parameters $\rho_0$ and $r_0$, the differential of the black hole mass is
\begin{align}
dM
&=
\left(\frac{\partial M}{\partial r_H}\right)_{\rho_0,r_0}
dr_H
\nonumber\\
&=
\left[
\frac{1}{2}
-\frac{4\pi\rho_0r_H^2}
{\left(1+\dfrac{\gamma r_H^2}{r_0^2}\right)^8}
\right]dr_H.
\label{dM}
\end{align}

We now compare this expression with the first law of black hole thermodynamics,
\begin{equation}
dM=T_H\,dS,
\label{firstlaw}
\end{equation}
where $T_H$ is the Hawking temperature and $S$ is the black hole entropy. Using the Bekenstein--Hawking area law \cite{Gohain:2024eer}, the entropy is given by
\begin{equation}
S=\pi r_H^2=\frac{A_H}{4},
\label{entropy}
\end{equation}
with $A_H=4\pi r_H^2$ denoting the event horizon area. Substituting $dS=2\pi r_H\,dr_H$ into the first law, we obtain
\begin{align}
T_H
&=
\frac{1}{2\pi r_H}
\left(\frac{\partial M}{\partial r_H}\right)_{\rho_0,r_0}
\nonumber\\
&=
\frac{1}{4\pi r_H}
-\frac{2r_H\rho_0}
{\left(1+\dfrac{\gamma r_H^2}{r_0^2}\right)^8}.
\label{temperature}
\end{align}

The first term in Eq.~\eqref{temperature} represents the standard Schwarzschild contribution, whereas the second term describes the modification induced by the surrounding solitonic SFDM halo. This additional contribution lowers the Hawking temperature for fixed $r_H$, $\rho_0$, and $r_0$. In the limit $\rho_0\rightarrow0$, the Schwarzschild result, $T_H=1/(4\pi r_H)$, is recovered.

The consistency of this result with the surface-gravity definition of the Hawking temperature can be established analytically. In general, differentiating the horizon condition $h(r_H,M(r_H,\rho_0,r_0))=0$ with respect to $r_H$ gives
\begin{equation}
\left(\frac{\partial h}{\partial M}\right)_{r_H}
\left(\frac{\partial M}{\partial r_H}\right)_{\rho_0,r_0}
+h'(r_H)=0,
\end{equation}
where $h'(r_H)$ denotes the radial derivative evaluated at the horizon. Since the black hole mass enters the metric function through the term $-2M/r$, we have
\begin{equation}
\left(\frac{\partial h}{\partial M}\right)_{r_H}
=-\frac{2}{r_H}.
\end{equation}
It follows that
\begin{equation}
\left(\frac{\partial M}{\partial r_H}\right)_{\rho_0,r_0}
=\frac{r_H}{2}h'(r_H).
\end{equation}
Substituting this relation into Eq.~\eqref{temperature}, we recover the standard expression
\begin{equation}
T_H=\frac{h'(r_H)}{4\pi}
=\frac{\kappa_H}{2\pi},
\end{equation}
where $\kappa_H=h'(r_H)/2$ is the surface gravity.

\begin{figure}[H]
    \centering
    \includegraphics[scale=1]{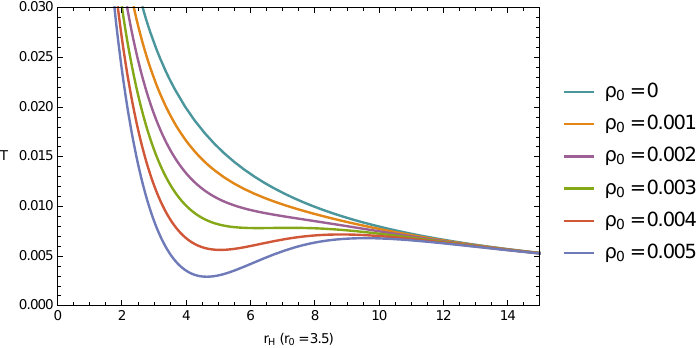}\\
    \includegraphics[scale=1]{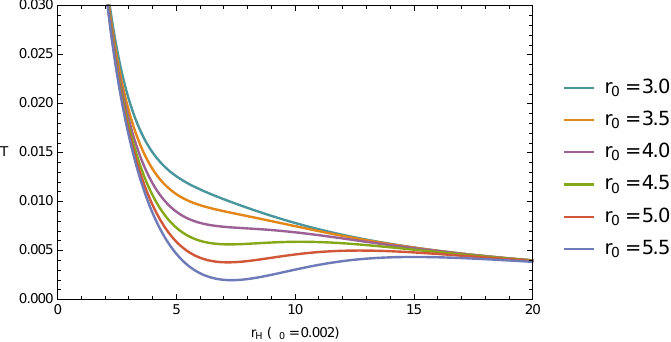}\\
    \caption{Hawking temperature $T_H$ as a function of the event horizon radius $r_H$ for the solitonic SFDM halo. The upper panel shows the effect of varying the central density $\rho_0$ for fixed $r_0=3.5$, while the lower panel shows the effect of varying the characteristic scale $r_0$ for fixed $\rho_0=0.002$.}
    \label{T}
\end{figure}

Figure~\ref{T} displays the Hawking temperature as a function of the event horizon radius for different solitonic SFDM halo parameters. The upper panel shows the effect of varying the central density $\rho_0$ while keeping the characteristic scale fixed at $r_0=3.5$. We consider $\rho_0=0$, $0.001$, $0.002$, $0.003$, $0.004$, and $0.005$. The lower panel illustrates the effect of varying the characteristic scale, with $\rho_0=0.002$ and $r_0=3.0$, $3.5$, $4.0$, $4.5$, $5.0$, and $5.5$.

In the absence of the halo, the temperature follows the usual Schwarzschild behavior, decreasing monotonically with increasing horizon radius. When the SFDM halo is present, however, the temperature profile develops a minimum. The location and depth of this minimum depend on the halo parameters, demonstrating that both the central density and characteristic length scale can substantially modify the thermal behavior of the black hole. These extrema are particularly important because they are associated with divergences of the heat capacity and separate distinct thermodynamic branches.

To examine the local thermodynamic stability of the black hole, we consider its heat capacity at fixed halo parameters, $\rho_0$ and $r_0$. It is defined as
\begin{align}
C_H
&=
\left(\frac{\partial M}{\partial T_H}\right)_{\rho_0,r_0}
=
\frac{\displaystyle
\left(\frac{\partial M}{\partial r_H}\right)_{\rho_0,r_0}}
{\displaystyle
\left(\frac{\partial T_H}{\partial r_H}\right)_{\rho_0,r_0}}.
\label{heatcapacity_def}
\end{align}
Using Eqs.~\eqref{mass} and \eqref{temperature}, we obtain
\begin{equation}
C_H=
\frac{
\displaystyle
\frac{1}{2}
-\frac{4\pi\rho_0r_H^2}
{\left(1+\dfrac{\gamma r_H^2}{r_0^2}\right)^8}
}{
\displaystyle
-\frac{1}{4\pi r_H^2}
-\frac{2r_0^{16}
\left(r_0^2-15\gamma r_H^2\right)\rho_0}
{\left(r_0^2+\gamma r_H^2\right)^9}
}.
\label{heatcapacity}
\end{equation}

A positive heat capacity means that the black hole temperature increases as its mass increases, so that adding energy raises its temperature. Conversely, a negative heat capacity implies that the temperature decreases as the mass increases: the black hole becomes cooler as it gains energy and hotter as it loses energy. This counterintuitive behavior can lead to runaway energy exchange with a thermal reservoir and signals local thermodynamic instability. Thus, the sign of the heat capacity distinguishes locally stable and unstable thermodynamic branches \cite{Mann:2025xrb,Singh:2025svv}.

In the Schwarzschild limit, $\rho_0=0$, the heat capacity reduces to
\begin{equation}
C_H^{\rm Schwarzschild}=-2\pi r_H^2,
\end{equation}
which is negative for all $r_H>0$, reflecting the well-known local thermodynamic instability of the Schwarzschild black hole \cite{Benkrane:2025ukw}. In contrast, the presence of the solitonic SFDM halo modifies the heat-capacity profile and can give rise to alternating positive and negative branches. The positive branches correspond to locally stable black hole configurations, whereas the negative branches indicate thermodynamic instability.

The divergences of the heat capacity occur when
\begin{equation}
\left(\frac{\partial T_H}{\partial r_H}\right)_{\rho_0,r_0}=0,
\end{equation}
provided that the numerator in Eq.~\eqref{heatcapacity_def} remains finite and nonzero. These points identify the extrema of the Hawking temperature and mark the boundaries between neighboring thermodynamic branches. In the parameter regime where $\partial M/\partial r_H>0$, the sign of the heat capacity is determined by the slope of the temperature:
\begin{equation}
\frac{\partial T_H}{\partial r_H}>0
\quad\Longrightarrow\quad C_H>0,
\qquad
\frac{\partial T_H}{\partial r_H}<0
\quad\Longrightarrow\quad C_H<0.
\end{equation}
Consequently, the nonmonotonic temperature profile induced by the SFDM halo can produce multiple transitions between locally stable and unstable configurations as the horizon radius varies.

\begin{figure}[H]
    \centering
    \includegraphics[scale=1]{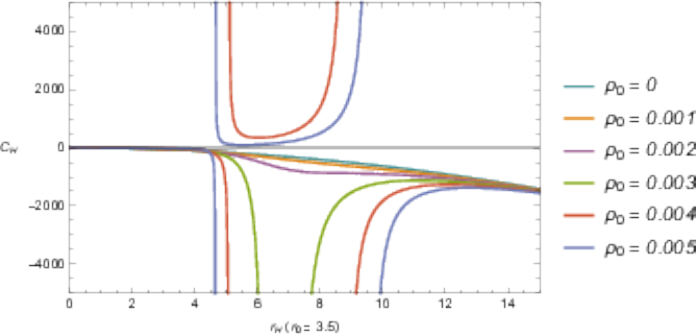}\\
    \includegraphics[scale=1]{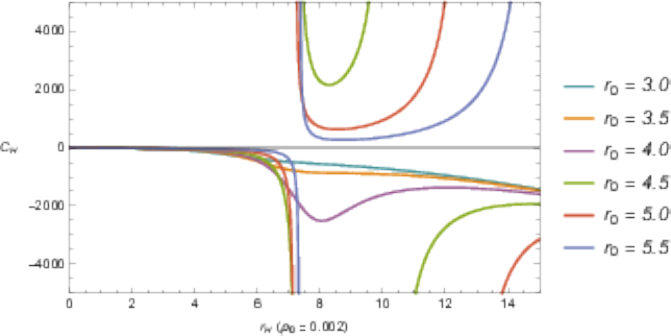}\\
    \caption{Heat capacity $C_H$ as a function of the event horizon radius $r_H$ for different solitonic SFDM halo parameters. The upper panel shows the effect of varying $\rho_0$ for fixed $r_0=3.5$, while the lower panel shows the effect of varying $r_0$ for fixed $\rho_0=0.002$.}
    \label{ch}
\end{figure}

To investigate the global thermodynamic behavior of the black hole, we consider the Gibbs free energy, defined by
\begin{equation}
G=M-T_HS.
\label{gibbs_def}
\end{equation}
Substituting Eqs.~\eqref{mass}, \eqref{temperature}, and \eqref{entropy} into this definition, we obtain
\begin{align}
G
={}&
\frac{r_H}{4}
+\frac{2\pi\rho_0r_H^3}
{\left(1+\dfrac{\gamma r_H^2}{r_0^2}\right)^8}
\nonumber\\
&-\frac{4\pi\rho_0r_H^3}{3}
{}_2F_1\left(
\frac{3}{2},8;\frac{5}{2};
-\frac{\gamma r_H^2}{r_0^2}
\right).
\label{gibbs}
\end{align}

The Gibbs free energy provides a criterion for comparing the thermodynamic preference of black-hole configurations with respect to a specified reference background. In particular, $G<0$ indicates that the black-hole configuration is favored over a reference state with vanishing Gibbs free energy, whereas $G>0$ indicates that it is disfavored in this comparison. In the Schwarzschild limit, the Gibbs free energy reduces to
\begin{equation}
G_{\rm Schwarzschild}=\frac{r_H}{4}.
\end{equation}

The SFDM contribution introduces a nonlinear dependence on the horizon radius through both the mass and thermal terms. Consequently, the Gibbs free energy departs from the linear Schwarzschild behavior, with the magnitude of this deviation governed by the central density and characteristic scale of the halo.

To further investigate the thermodynamic behavior, we examine the Gibbs free energy, entropy, and heat capacity as functions of the Hawking temperature. Since these quantities are parametrized by the event horizon radius, we consider
\begin{equation}
G=G(r_H),\qquad
T_H=T_H(r_H),\qquad
S=S(r_H),
\end{equation}
and represent them parametrically as functions of $T_H$.

\begin{figure}[H]
    \centering
    \includegraphics[scale=1]{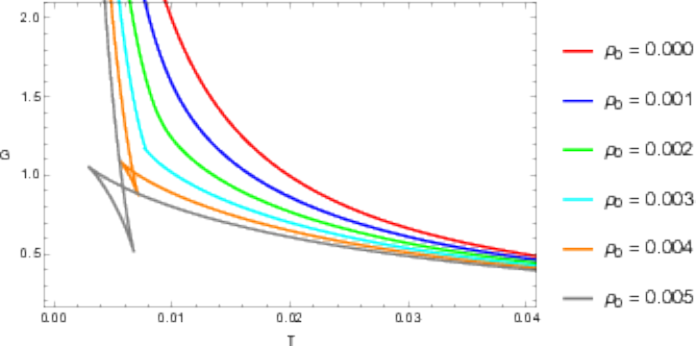}\\
    \includegraphics[scale=1]{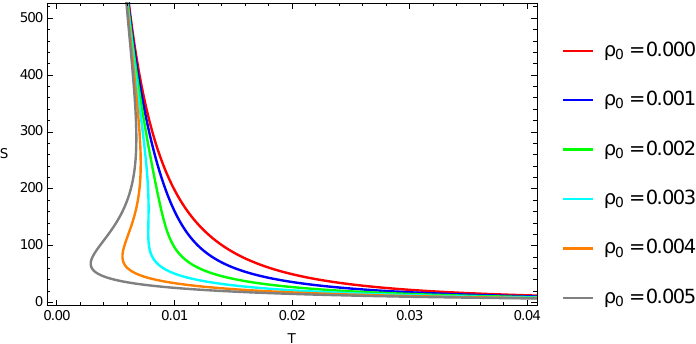}\\
    \includegraphics[scale=1]{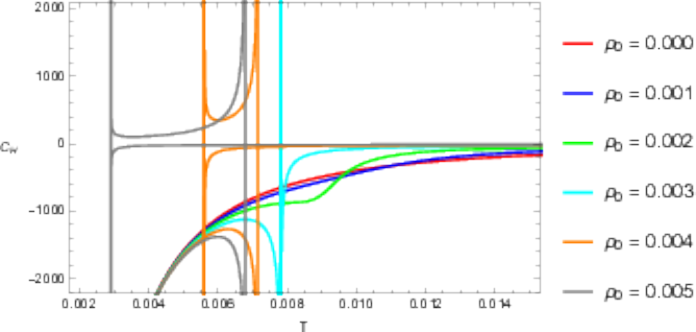}\\
    \caption{Gibbs free energy $G$, entropy $S$, and heat capacity $C_H$ as functions of the Hawking temperature $T_H$ for different values of the central density $\rho_0$ of the solitonic SFDM halo. The characteristic scale is fixed at $r_0=3.5$.}
    \label{Trans}
\end{figure}

Figure~\ref{Trans} illustrates the Gibbs free energy $G$, entropy $S$, and heat capacity $C_H$ as functions of the Hawking temperature $T_H$ for different values of the central density $\rho_0$, while keeping the characteristic scale fixed at $r_0=3.5$. We consider six density values,
\begin{equation}
\rho_0=0,\;0.001,\;0.002,\;0.003,\;0.004,\;0.005.
\end{equation}
The curves are constructed by varying the horizon radius over the range $0<r_H\leq50$.

The parametric curves exhibit a multibranch structure due to the nonmonotonic behavior of the Hawking temperature. In particular, different horizon radii can correspond to the same Hawking temperature, giving rise to distinct thermodynamic configurations. The appearance of these branches is accompanied by divergences in the heat capacity at the extrema of the temperature profile. As the central density increases, the temperature profile and the corresponding thermodynamic curves are modified, changing the locations of the critical points and the temperature intervals occupied by the different branches.

The critical points can be identified from the condition
\begin{equation}
\left(\frac{\partial T_H}{\partial r_H}\right)_{\rho_0,r_0}=0.
\end{equation}
At these points, provided that $\partial M/\partial r_H$ remains finite and nonzero, the heat capacity diverges
\begin{equation}
C_H=
\frac{
\left(\dfrac{\partial M}{\partial r_H}\right)_{\rho_0,r_0}
}{
\left(\dfrac{\partial T_H}{\partial r_H}\right)_{\rho_0,r_0}
}
\longrightarrow\pm\infty.
\end{equation}
Thus, the extrema of the Hawking temperature mark the boundaries between neighboring thermodynamic branches and are associated with changes in local thermodynamic stability.

The behavior of the Gibbs free energy near these critical points can be examined using the thermodynamic identity
\begin{equation}
dG=-S\,dT_H.
\end{equation}
At fixed halo parameters, it follows that
\begin{equation}
\left(\frac{\partial G}{\partial T_H}\right)_{\rho_0,r_0}
=-S,
\end{equation}
and
\begin{equation}
\left(\frac{\partial^2G}{\partial T_H^2}\right)_{\rho_0,r_0}
=-\left(\frac{\partial S}{\partial T_H}\right)_{\rho_0,r_0}
=-\frac{C_H}{T_H}.
\end{equation}

These relations clarify the thermodynamic behavior at the turning points of the temperature profile. At a critical point with nonzero $T_H$, the entropy $S=\pi r_H^2$ remains finite and continuous, and the first derivative of the Gibbs free energy with respect to temperature remains finite. However, its second derivative diverges together with the heat capacity. This behavior characterizes a second-order phase transition in the Ehrenfest classification.

For the temperature profiles exhibiting two extrema, the corresponding two divergences of the heat capacity identify two distinct second-order phase transitions. They separate the thermodynamic branches and mark the successive changes between locally stable and unstable configurations. The triangular structures in the thermodynamic curves become increasingly pronounced as the central density is varied, reflecting the modification of the temperature range and the extent of the different branches. In contrast, in the Schwarzschild limit, $\rho_0=0$, the Hawking temperature decreases monotonically with the horizon radius and the heat capacity remains negative. Therefore, the critical points and associated second-order phase transitions discussed above are absent in the Schwarzschild case.

\section{Rational Periodic Orbits}
Bound orbits of massive particles provide a valuable framework for exploring the dynamics of compact objects in strong gravitational fields. Their orbital structure offers insight into relativistic periapsis precession, the motion of compact binaries, and the gravitational-wave signals generated during orbital evolution. In contrast to Newtonian bound orbits, which are closed ellipses, relativistic trajectories generally exhibit periapsis precession. As a result, a particle does not return to its initial position after a single radial oscillation. This characteristic behavior gives rise to the zoom--whirl structure of relativistic orbits and motivates the investigation of rational periodic trajectories.

We begin by considering the radial motion of a massive test particle in the static, spherically symmetric black hole spacetime described by the metric function $h(r)$. The radial equation can be written as
\begin{equation}
\frac{E^2-\epsilon^2}{2}
=
\frac{1}{2}\dot{r}^{\,2}
+\frac{L^2}{2r^2}h(r)
+\frac{\epsilon^2}{2}[h(r)-1],
\end{equation}
where $E$ and $L$ denote the conserved energy and angular momentum, respectively, $\epsilon=1$ for a massive particle, and the overdot represents differentiation with respect to proper time. Equivalently, the radial equation takes the form
\begin{equation}
E^2
=
\dot{r}^{\,2}+V_{\rm eff}(r),
\label{radial_energy_periodic}
\end{equation}
with the effective potential given by
\begin{equation}
V_{\rm eff}(r)
=
\left(\frac{L^2}{r^2}+\epsilon^2\right)h(r).
\label{veff_periodic}
\end{equation}

To describe the orbital trajectory in terms of the azimuthal angle, we introduce the inverse radial coordinate $u=1/r$. Using the conservation of angular momentum, $d\phi/d\tau=L/r^2$, Eq.~\eqref{radial_energy_periodic} can be recast as
\begin{equation}
\frac{E^2-\epsilon^2}{2}
=
\frac{L^2}{2}\left(\frac{du}{d\phi}\right)^2
+\frac{L^2u^2}{2}h(u)
+\frac{\epsilon^2}{2}[h(u)-1].
\end{equation}

Differentiating with respect to $\phi$ then yields
\begin{equation}
\frac{du}{d\phi}
\left[
L^2\frac{d^2u}{d\phi^2}
+L^2u h(u)
+\frac{L^2u^2}{2}\frac{dh}{du}
+\frac{\epsilon^2}{2}\frac{dh}{du}
\right]=0.
\end{equation}

For noncircular orbits, the resulting orbital equation is therefore
\begin{equation}
\frac{d^2u}{d\phi^2}
+u h(u)
+\frac{u^2}{2}\frac{dh}{du}
+\frac{\epsilon^2}{2L^2}\frac{dh}{du}
=0.
\label{orbit_equation_periodic}
\end{equation}

This equation determines the angular evolution of the particle and describes the radial oscillations underlying the zoom--whirl structure. A bound trajectory may be circular, with a constant orbital radius, or noncircular, in which the particle moves between two radial turning points: the periapsis $r_1$ and the apoapsis $r_2$, satisfying $r_1<r_2$. These turning points are determined by
\begin{equation}
E^2=V_{\rm eff}(r_{1,2}).
\label{turningpoints}
\end{equation}

Circular orbits, for which $du/d\phi=0$, satisfy the additional equilibrium condition $V_{\rm eff}'(r_c)=0$.

The origin of periapsis precession can be illustrated by considering the Schwarzschild limit, in which $h(r)=1-r_s/r$. In this case, Eq.~\eqref{orbit_equation_periodic} becomes
\begin{equation}
\frac{d^2u}{d\phi^2}+u
-\frac{3r_s}{2}u^2
-\frac{\epsilon^2r_s}{2L^2}=0.
\end{equation}

For a massive particle with $\epsilon=1$, the weak-field approximation gives
\begin{equation}
u(\phi)\approx
\frac{r_s}{2L^2}
\left[
1+e\cos\left(
\left(1-\frac{3r_s^2}{4L^2}\right)\phi
\right)
\right],
\label{schwarzschild_orbit_approx}
\end{equation}
where $e$ is the orbital eccentricity. If the particle is initially at periapsis, taken to be $\phi=0$, the next periapsis occurs after an azimuthal advance of
\begin{equation}
\Delta\phi\approx
2\pi\left(1+\frac{3r_s^2}{4L^2}\right)>2\pi.
\end{equation}
The relativistic correction therefore produces a periapsis advance, so the trajectory does not close after a single radial oscillation. This illustrates why the periodicity of relativistic bound orbits must be characterized by both their radial and azimuthal motion.

We now characterize the noncircular bound trajectories by determining the radial and azimuthal periods. Setting $\epsilon=1$ in Eq.~\eqref{radial_energy_periodic}, we obtain
\begin{equation}
\frac{dr}{d\tau}
=
\sqrt{E^2-V_{\rm eff}(r)},
\qquad
V_{\rm eff}(r)=
\left(\frac{L^2}{r^2}+1\right)h(r).
\label{radial_equation_periodic}
\end{equation}

The proper time required to complete one radial oscillation, from periapsis to apoapsis and back, is
\begin{equation}
\Delta\tau
=
2\int_{r_1}^{r_2}
\frac{dr}{\sqrt{E^2-V_{\rm eff}(r)}}.
\label{proper_period}
\end{equation}
Here, the turning points $r_1$ and $r_2$ are determined by Eq.~\eqref{turningpoints} and depend on the conserved quantities $E$ and $L$.

Because the particle also advances in azimuth during its radial motion, one radial period does not generally correspond to an angular displacement of $2\pi$. Using $d\phi/d\tau=L/r^2$, the total azimuthal advance during one complete radial oscillation is
\begin{equation}
\Delta\phi
=
2\int_{r_1}^{r_2}
\frac{L\,dr}
{r^2\sqrt{E^2-V_{\rm eff}(r)}}.
\label{azimuthal_period}
\end{equation}

The ratio of the azimuthal angle accumulated during one radial oscillation to $2\pi$ is then defined as
\begin{equation}
q\equiv\frac{\Delta\phi}{2\pi}.
\label{rational_q}
\end{equation}
For the periapsis-advancing bound orbits considered here, $q>1$. This ratio provides a convenient measure of the azimuthal advance associated with each radial oscillation and serves as the basis for classifying rational periodic trajectories.

A bound orbit closes after a finite number of radial oscillations if and only if $q$ is rational. Following the classification of zoom--whirl orbits, we write
\begin{equation}
q=1+w+\frac{v}{z},
\qquad
z,w,v\in\mathbb{Z},
\label{rational_condition}
\end{equation}
where $z$ and $w$ characterize the numbers of zooms and whirls, respectively, while $v$ is the vertex number, which distinguishes different orbital geometries with the same zoom and whirl numbers. For the configurations considered in this work, the integer triplets $(z,w,v)$ specify the rational azimuthal advance and the corresponding orbital closure. When this condition is satisfied, the particle returns to its initial position after $z$ complete radial oscillations. The total azimuthal advance over these oscillations is
\begin{equation}
z\Delta\phi
=
2\pi(z+wz+v),
\end{equation}
which is an integer multiple of $2\pi$. The resulting trajectory is therefore a closed rational periodic orbit.

Finally, for a given angular momentum $L$ and a selected set of integers $(z,w,v)$, the energy of the corresponding periodic orbit can be determined by solving
\begin{equation}
2\int_{r_1(L,E)}^{r_2(L,E)}
\frac{L\,dr}
{r^2\sqrt{E^2-V_{\rm eff}(r)}}
=
2\pi\left(1+w+\frac{v}{z}\right).
\label{energy_periodic_condition}
\end{equation}

The orbital configurations considered in this study are
\[
\begin{aligned}
&(1,0,1),\quad (1,1,1),\quad (2,1,1),\\
&(3,1,1),\quad (4,0,3),\quad (4,1,1),\\
&(4,1,3),\quad (4,2,1),\quad (5,0,4).
\end{aligned}
\]
For all nine orbital configurations, we fix the black-hole and SFDM parameters to
\[
r_s=2,\qquad L=4,\qquad
\rho_0=0.001,\qquad r_0=1.
\]

\begin{figure}[htbp]
    \centering
    \includegraphics[scale=0.4]{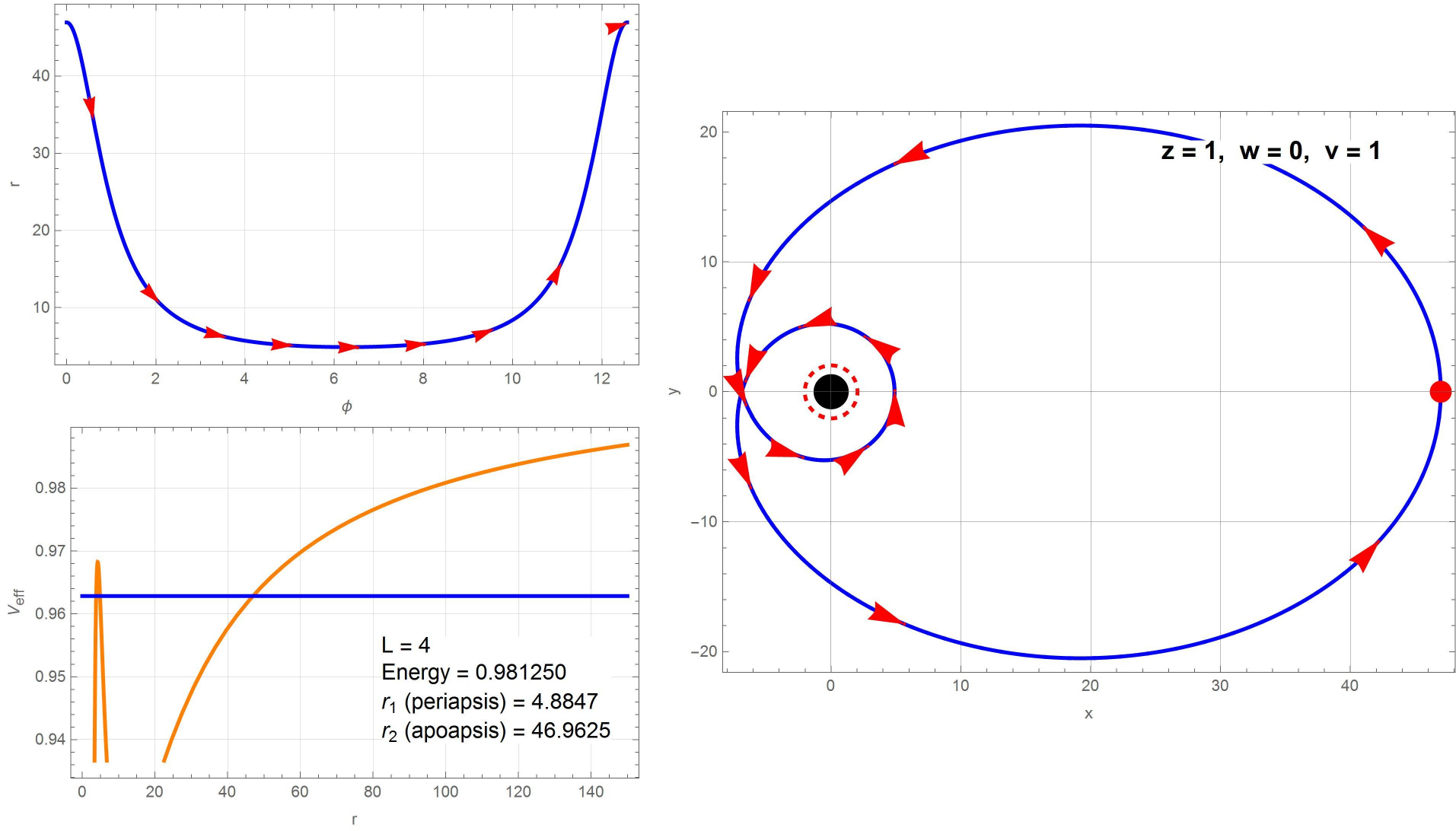}
    \includegraphics[scale=0.6]{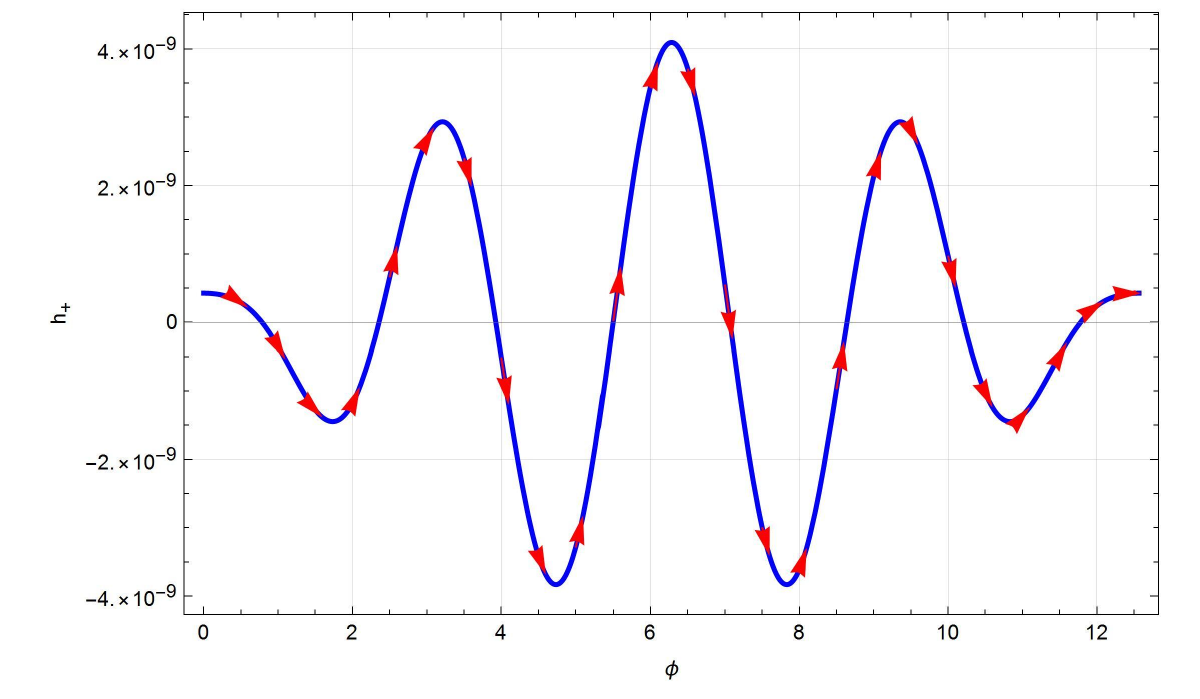}
    \caption{Orbital profiles and corresponding gravitational-wave signals for the rational periodic orbit $(z,w,v)=(1,0,1)$.}
    \label{fig:orbit_101}
\end{figure}

\begin{figure}[htbp]
    \centering
    \includegraphics[scale=0.4]{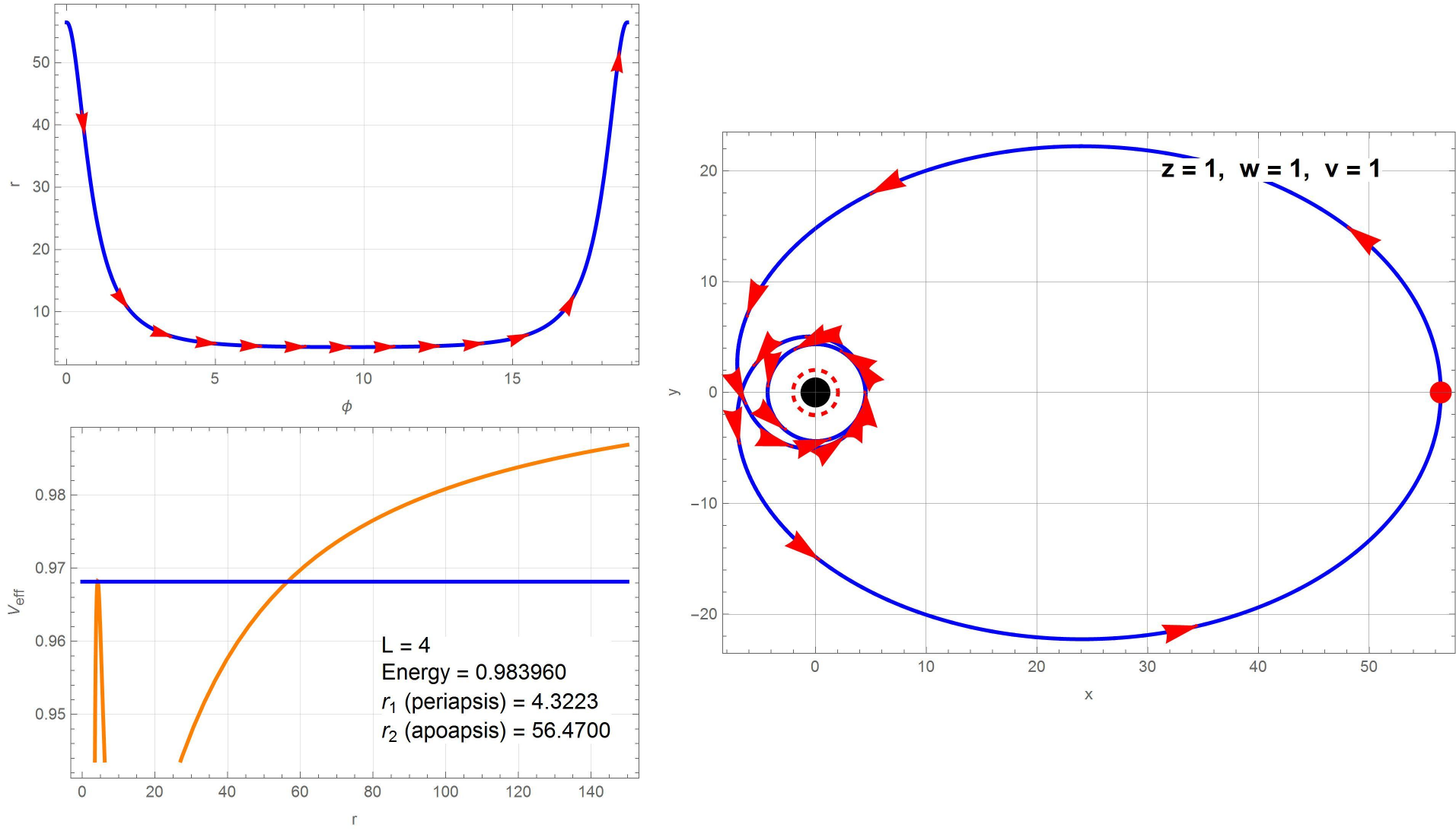}
    \includegraphics[scale=0.6]{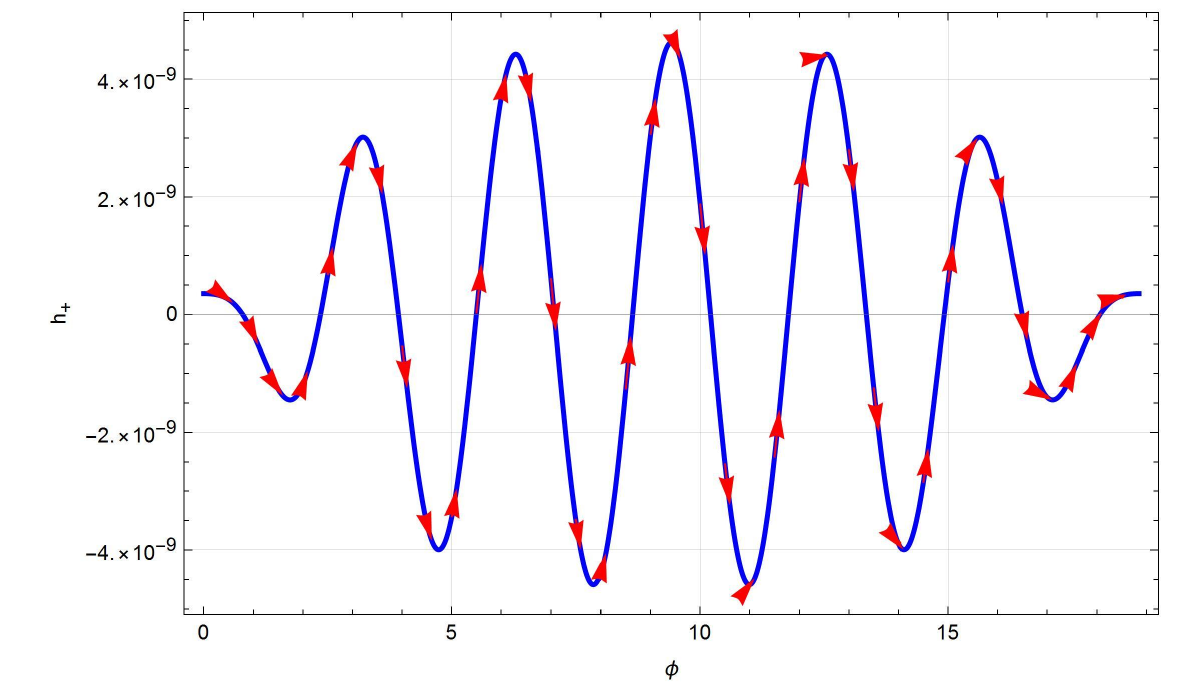}
    \caption{Orbital profiles and corresponding gravitational-wave signals for the rational periodic orbit $(z,w,v)=(1,1,1)$.}
    \label{fig:orbit_111}
\end{figure}

\begin{figure}[htbp]
    \centering
    \includegraphics[scale=0.4]{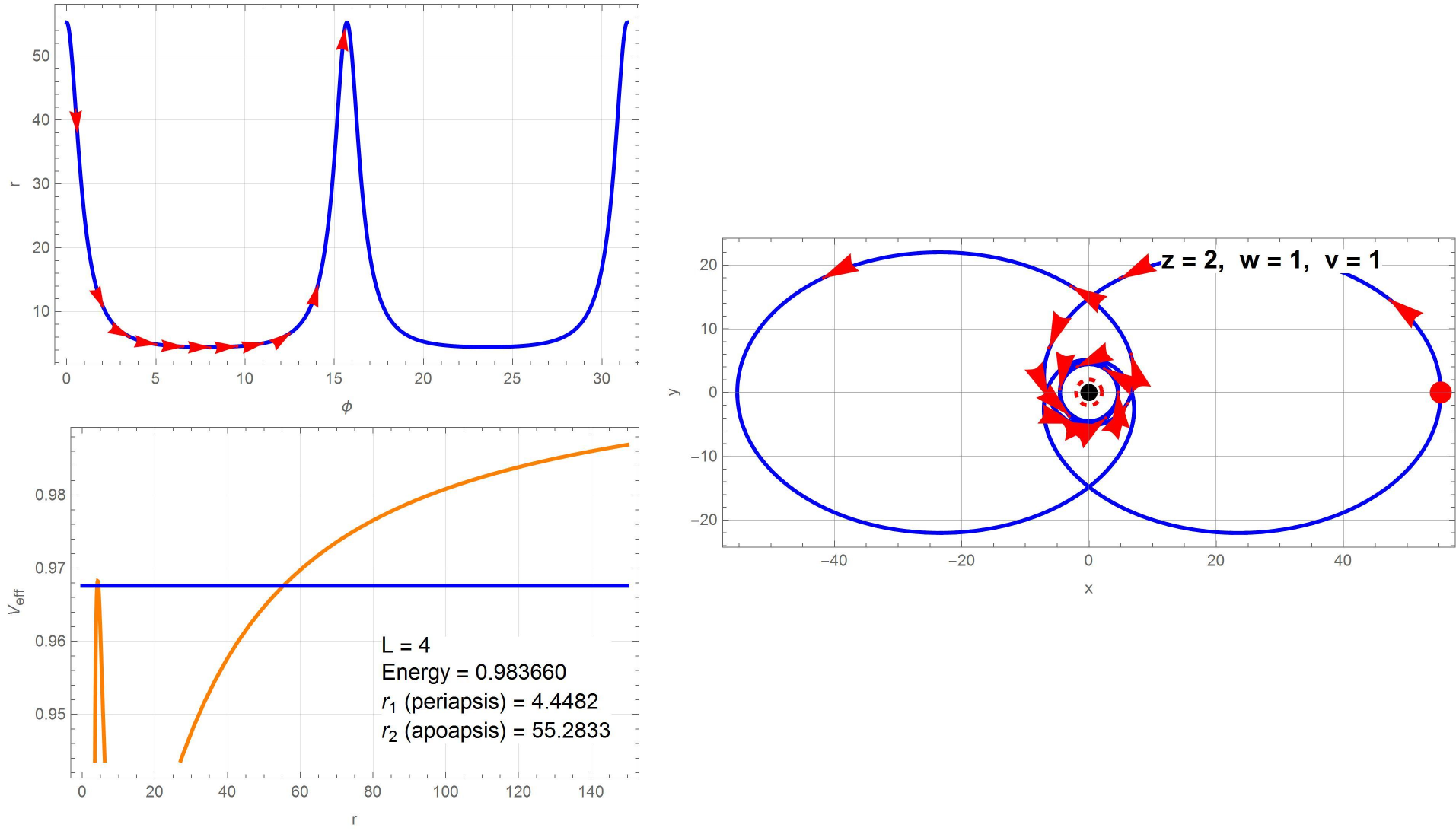}
    \includegraphics[scale=0.6]{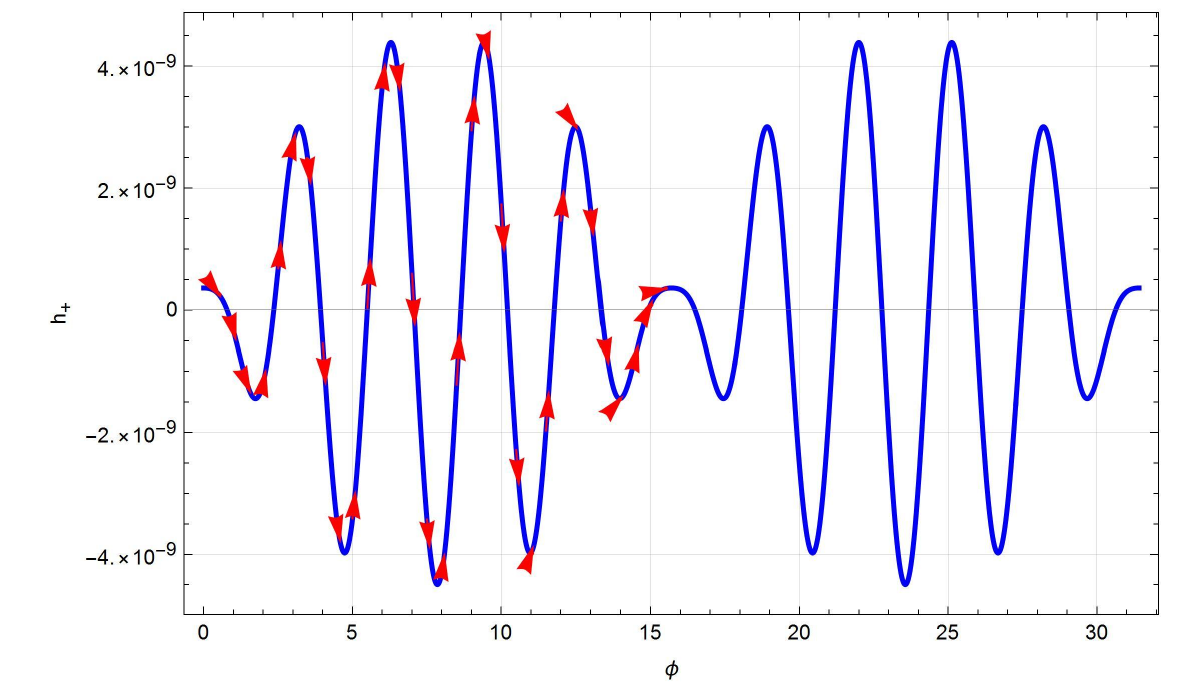}
    \caption{Orbital profiles and corresponding gravitational-wave signals for the rational periodic orbit $(z,w,v)=(2,1,1)$.}
    \label{fig:orbit_211}
\end{figure}

\begin{figure}[htbp]
    \centering
    \includegraphics[scale=0.4]{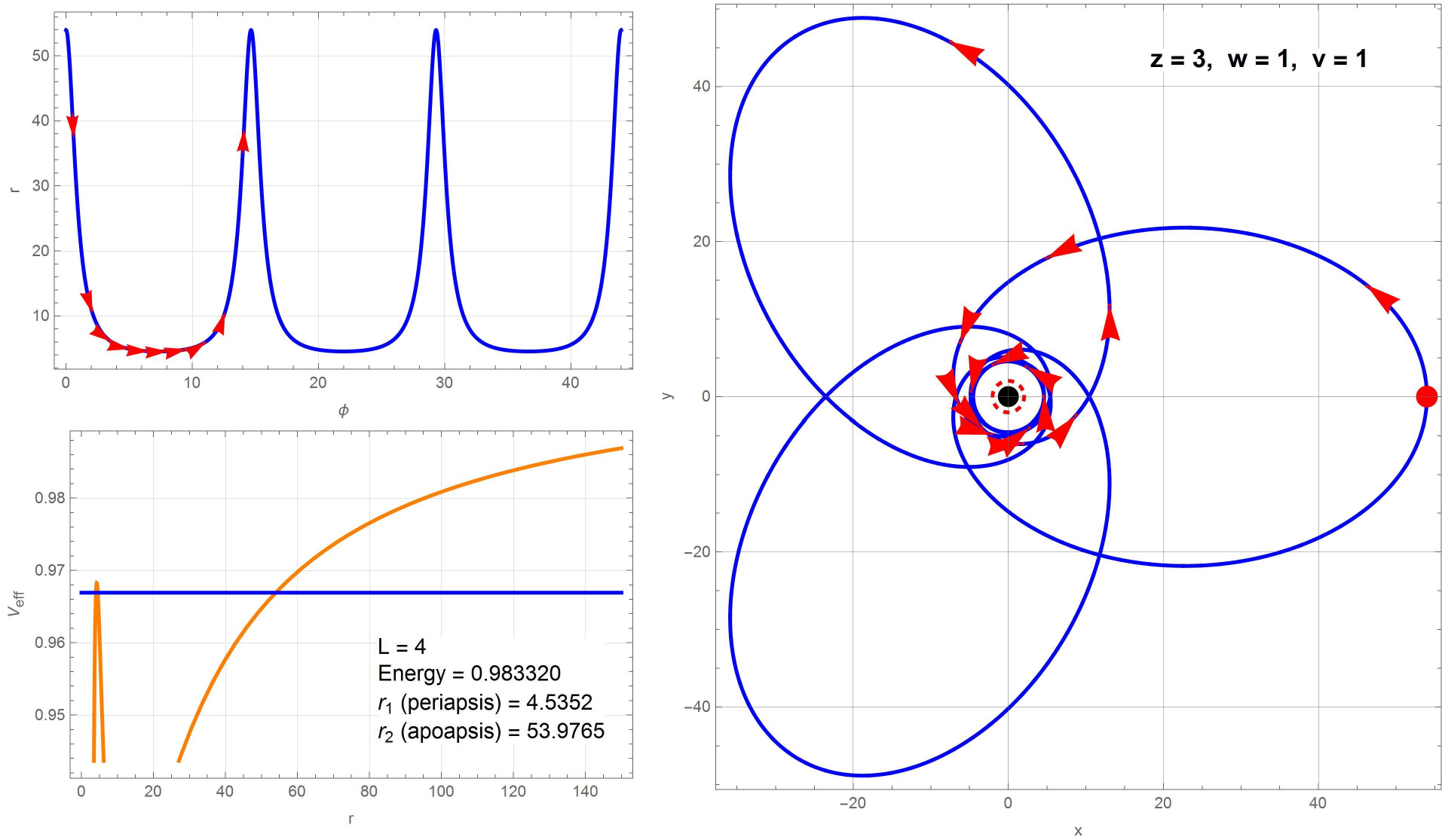}
    \includegraphics[scale=0.6]{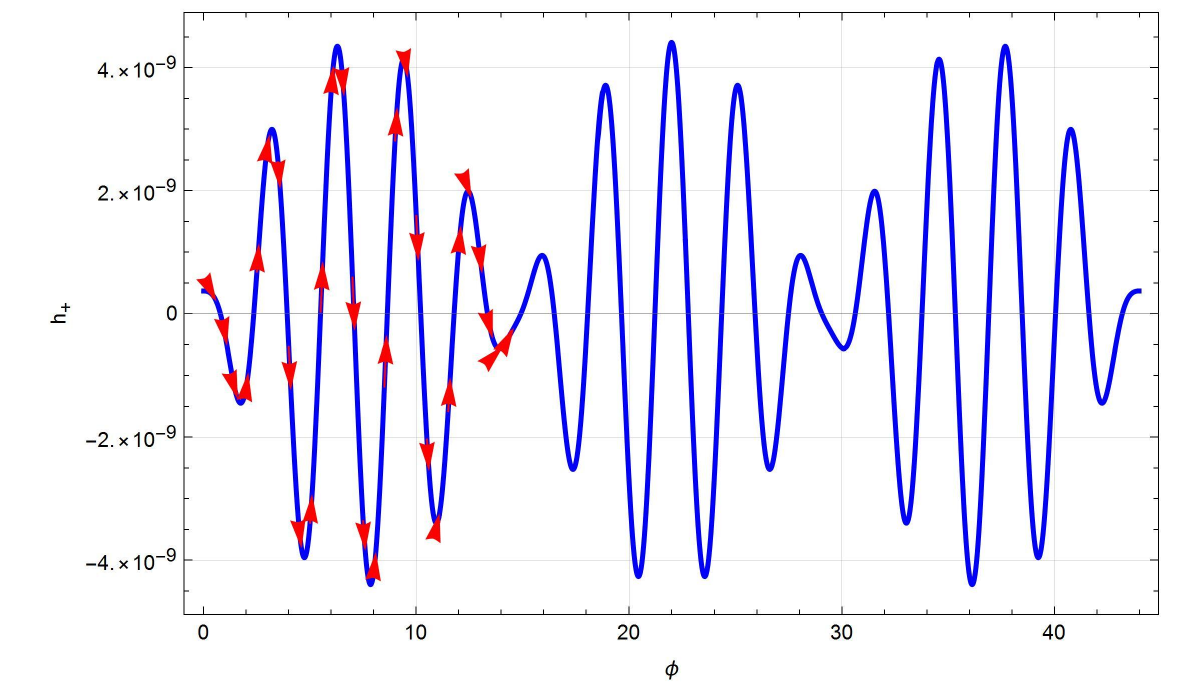}
    \caption{Orbital profiles and corresponding gravitational-wave signals for the rational periodic orbit $(z,w,v)=(3,1,1)$.}
    \label{fig:orbit_311}
\end{figure}

\begin{figure}[htbp]
    \centering
    \includegraphics[scale=0.4]{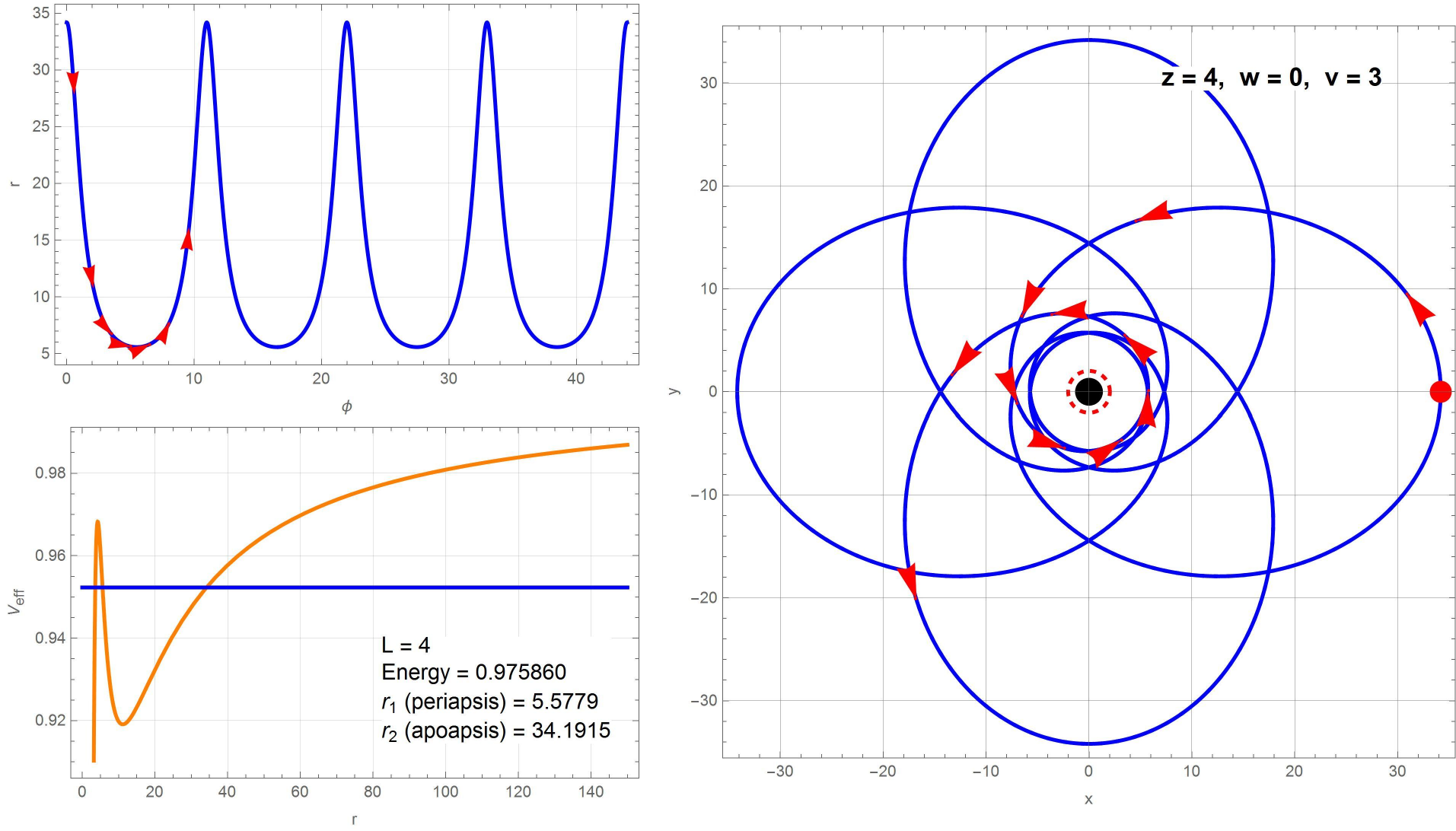}
    \includegraphics[scale=0.6]{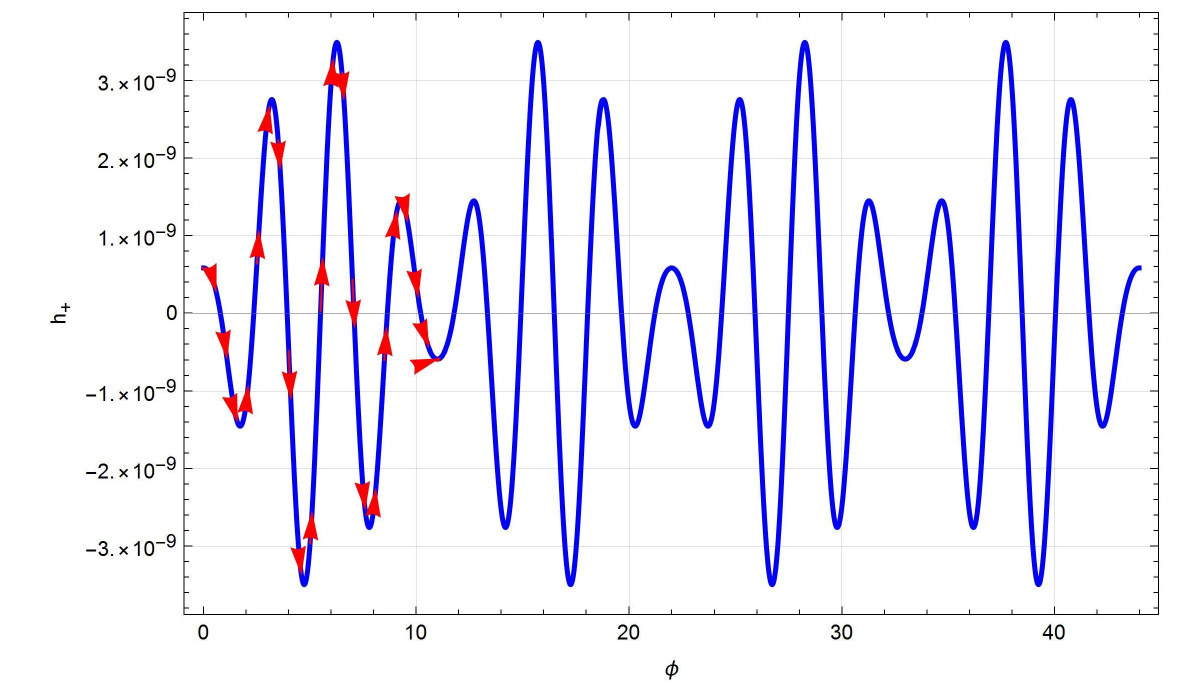}
    \caption{Orbital profiles and corresponding gravitational-wave signals for the rational periodic orbit $(z,w,v)=(4,0,3)$.}
    \label{fig:orbit_403}
\end{figure}

\begin{figure}[htbp]
    \centering
    \includegraphics[scale=0.4]{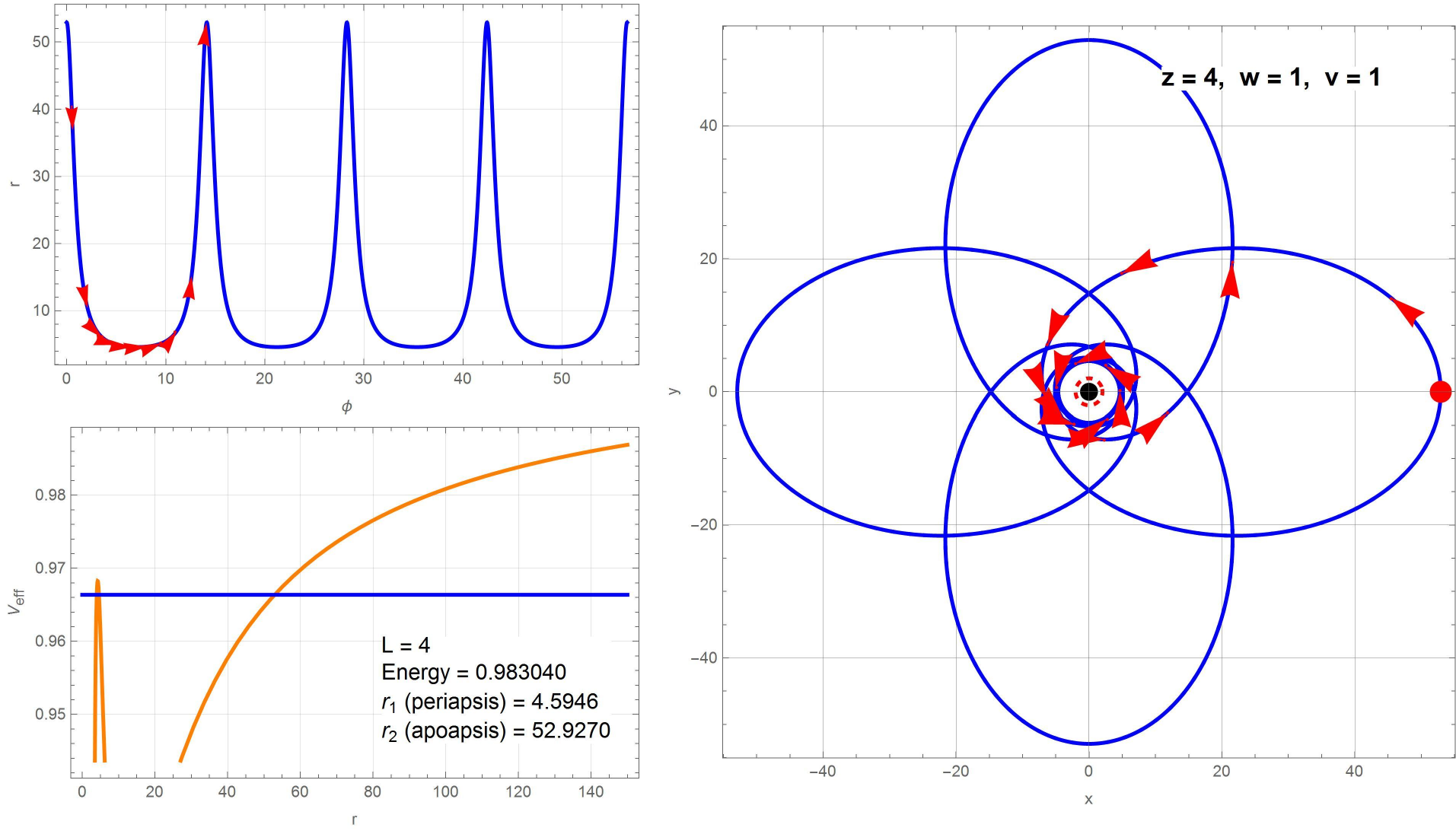}
    \includegraphics[scale=0.6]{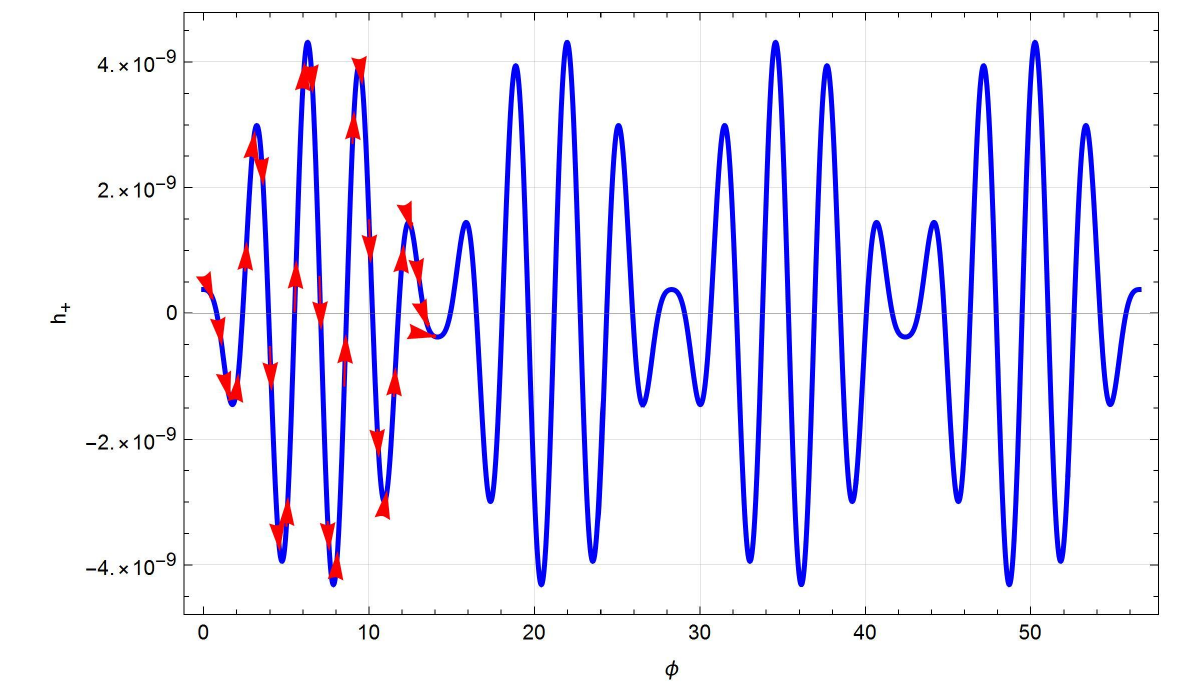}
    \caption{Orbital profiles and corresponding gravitational-wave signals for the rational periodic orbit $(z,w,v)=(4,1,1)$.}
    \label{fig:orbit_411}
\end{figure}

\begin{figure}[htbp]
    \centering
    \includegraphics[scale=0.4]{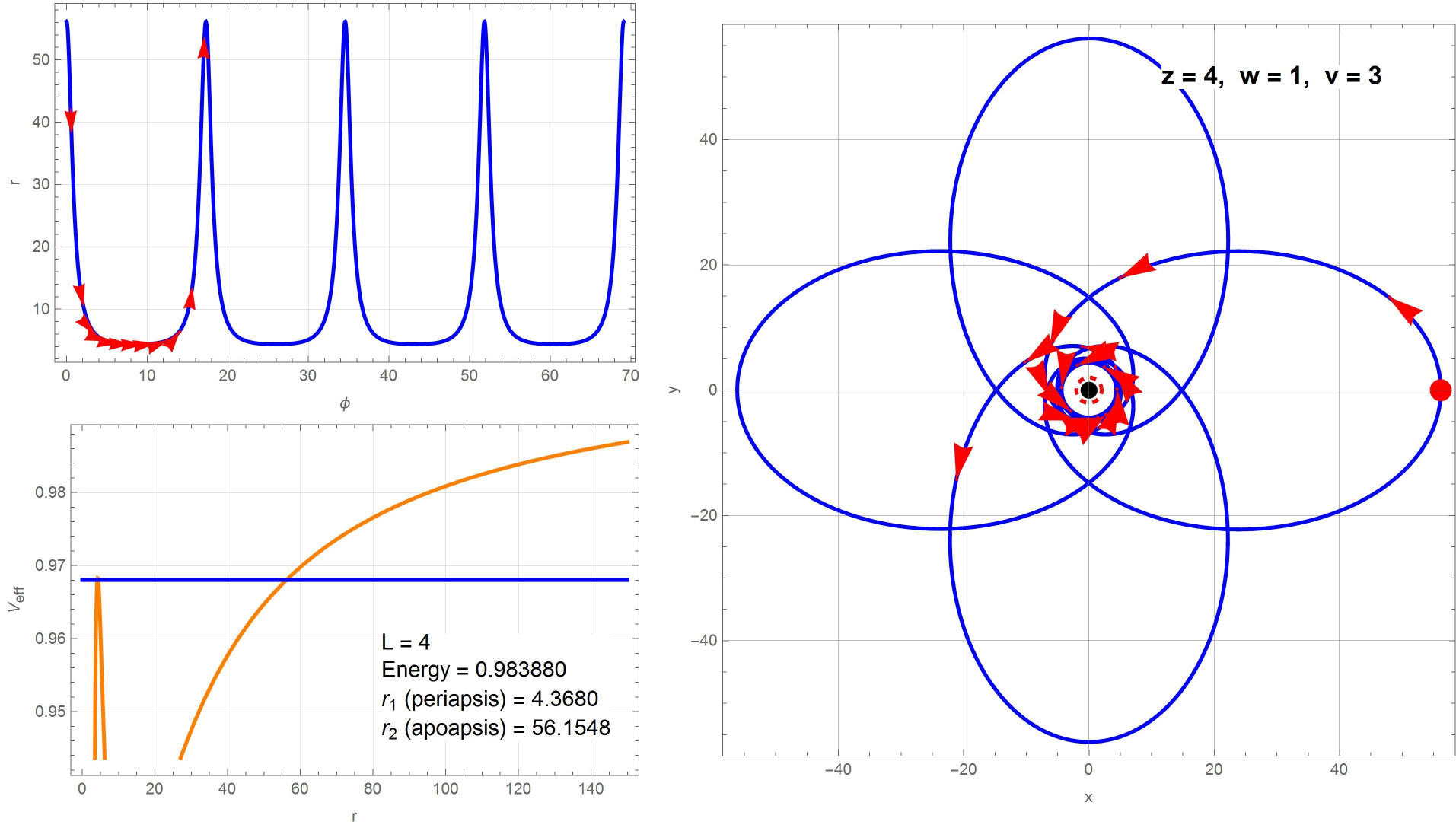}
    \includegraphics[scale=0.6]{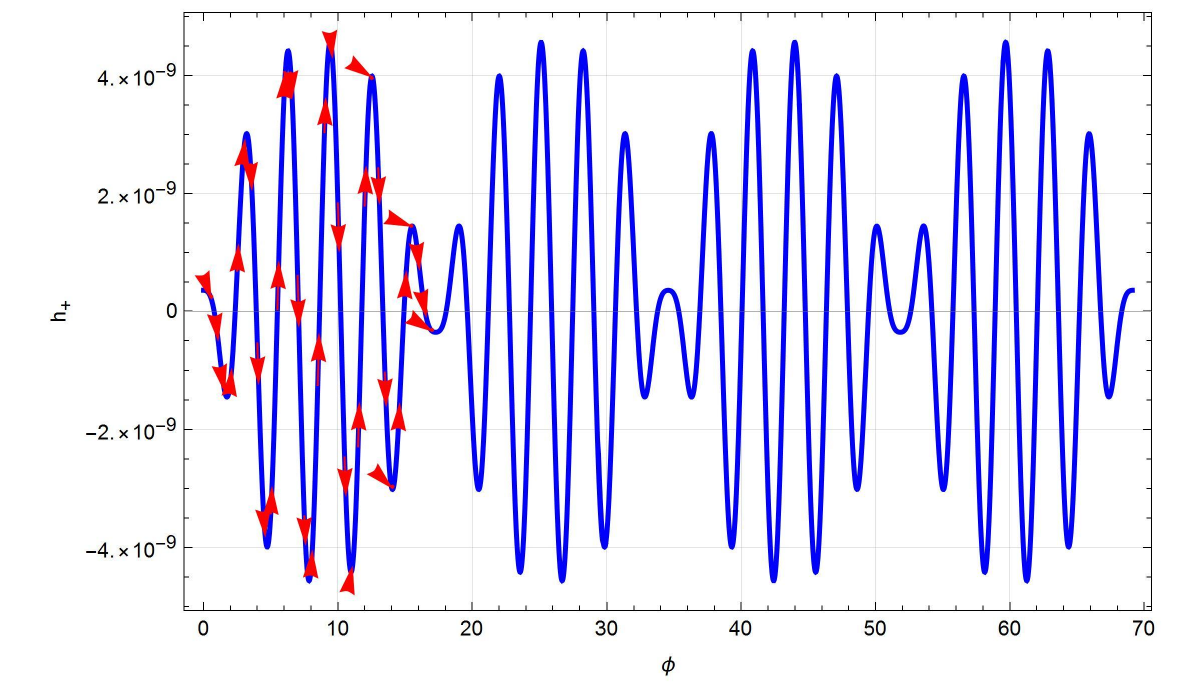}
    \caption{Orbital profiles and corresponding gravitational-wave signals for the rational periodic orbit $(z,w,v)=(4,1,3)$.}
    \label{fig:orbit_413}
\end{figure}

\begin{figure}[htbp]
    \centering
    \includegraphics[scale=0.4]{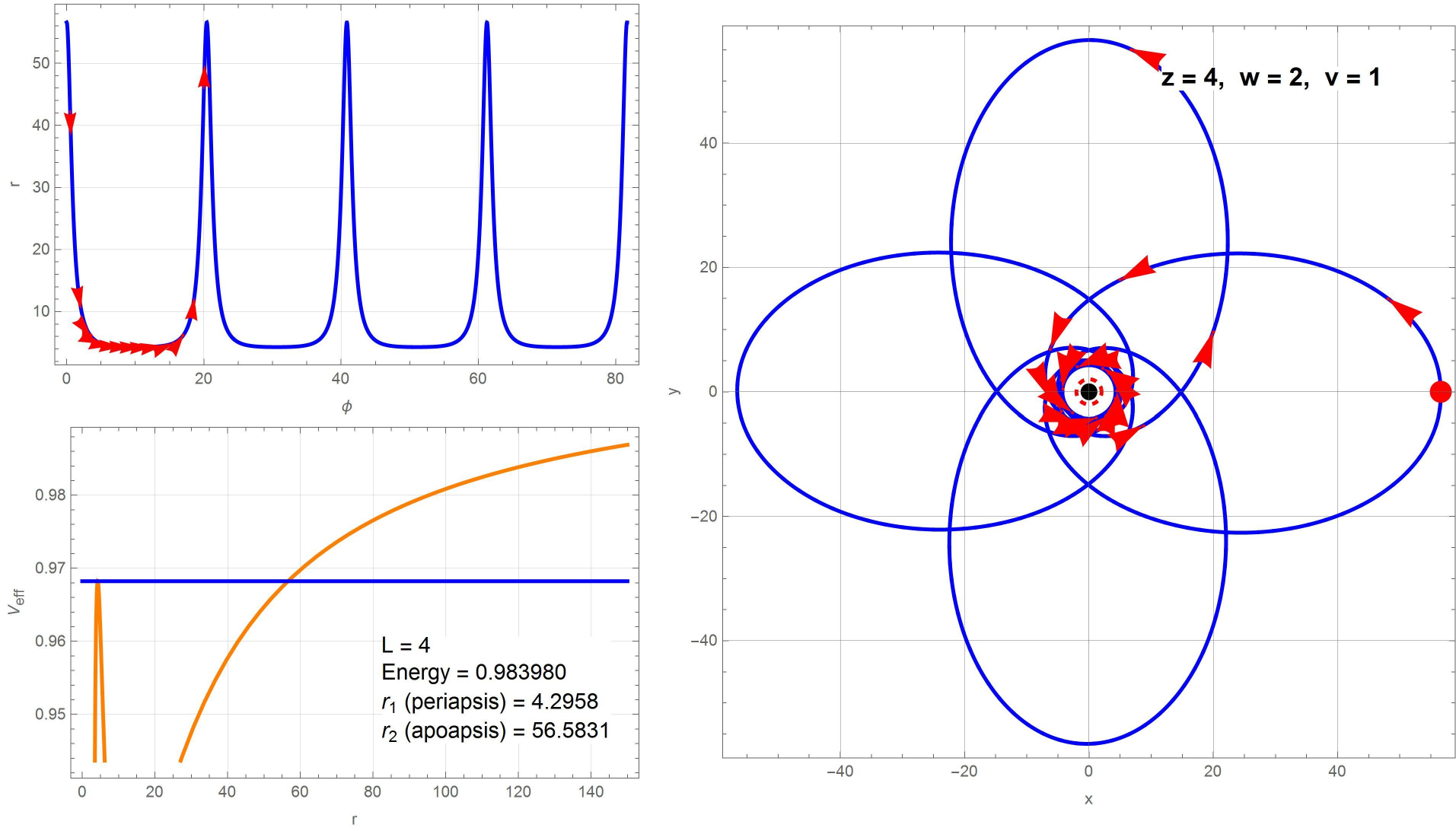}
    \includegraphics[scale=0.6]{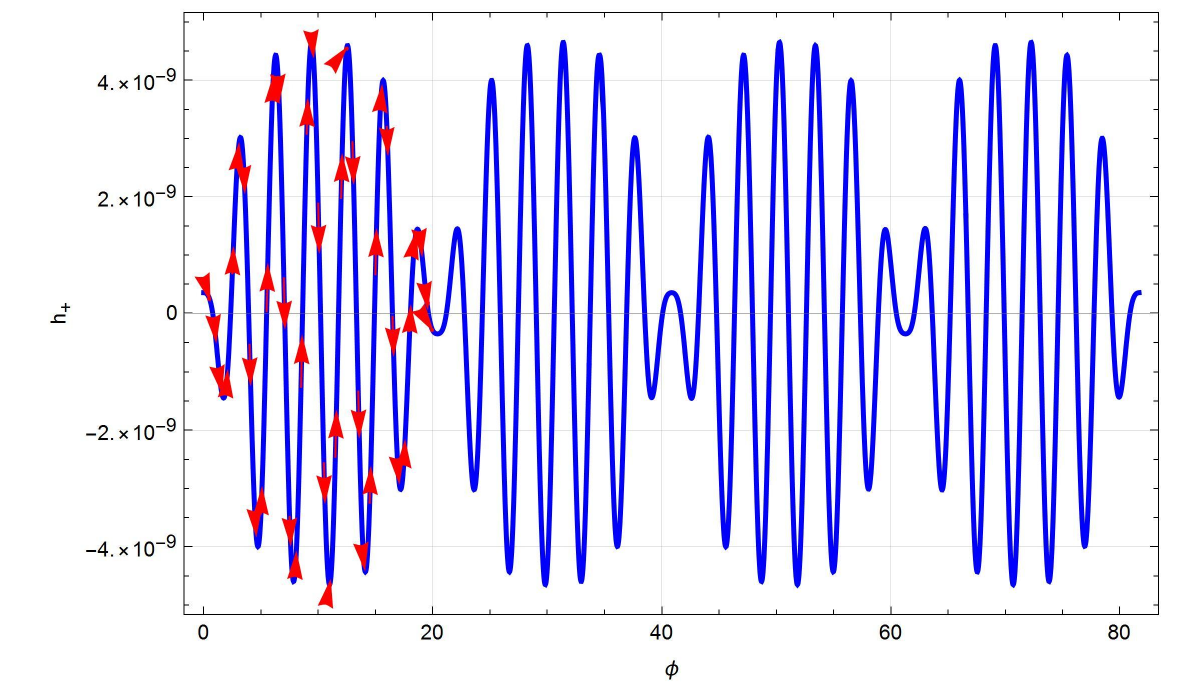}
    \caption{Orbital profiles and corresponding gravitational-wave signals for the rational periodic orbit $(z,w,v)=(4,2,1)$.}
    \label{fig:orbit_421}
\end{figure}

\begin{figure}[htbp]
    \centering
    \includegraphics[scale=0.4]{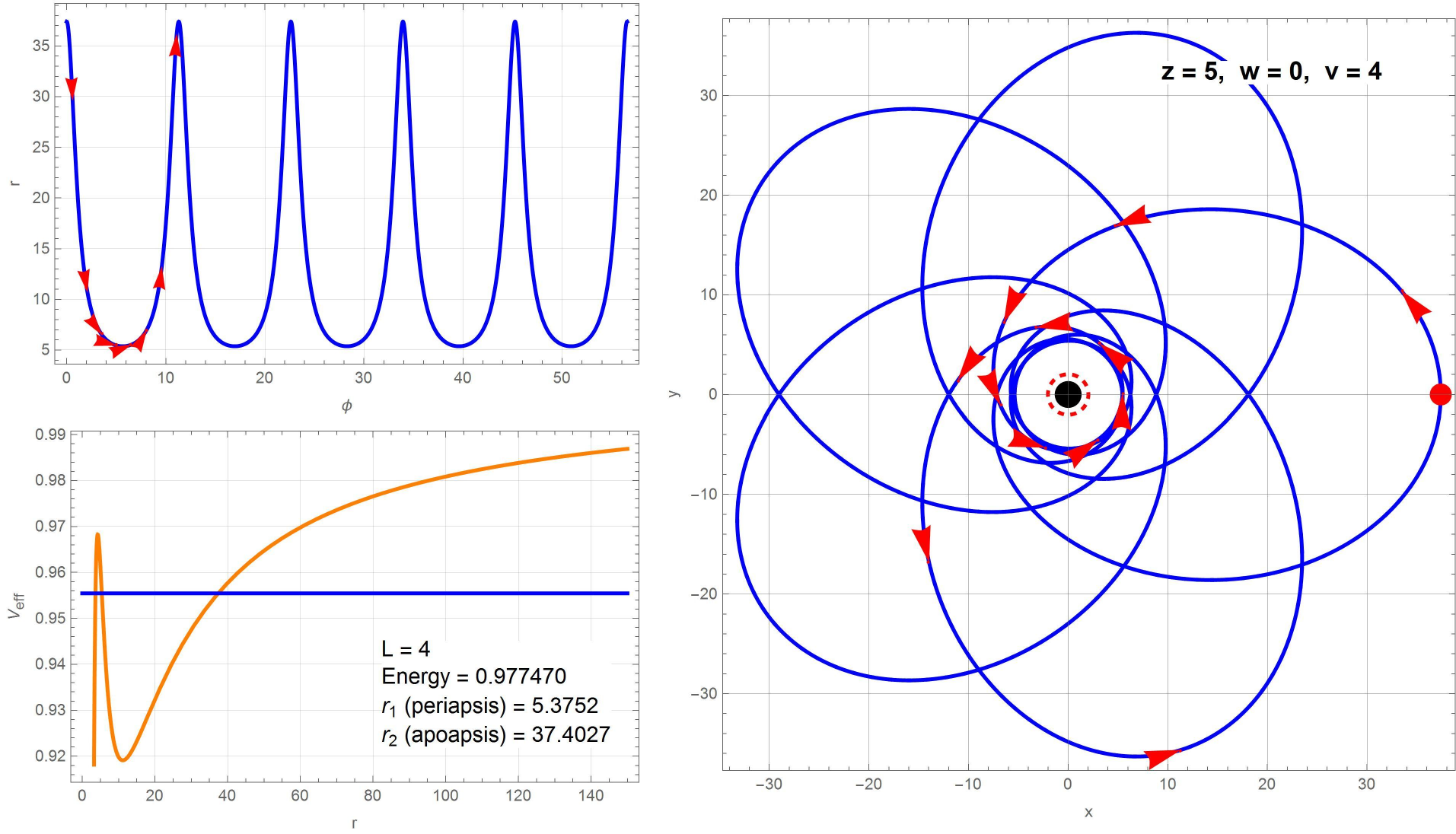} 
    \includegraphics[scale=0.6]{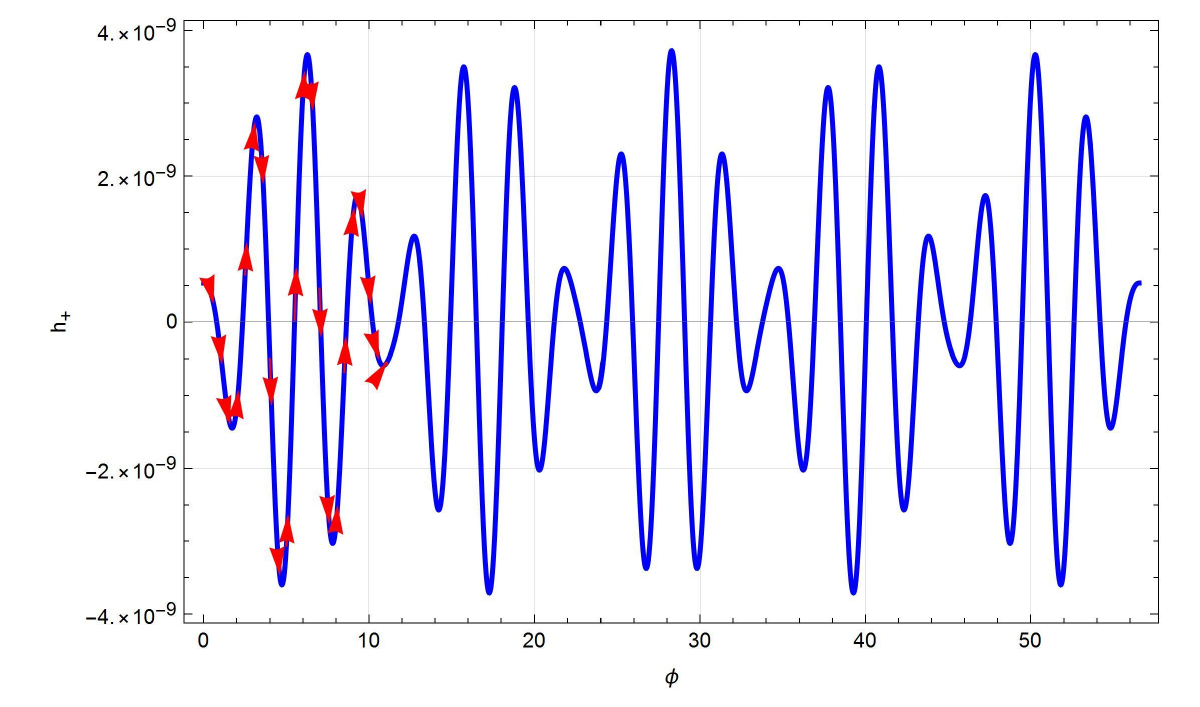}
    \caption{Orbital profiles and corresponding gravitational-wave signals for the rational periodic orbit $(z,w,v)=(5,0,4)$.}
    \label{fig:orbit_504}
\end{figure}

The corresponding orbital profiles and gravitational-wave signals are shown in Figs.~\ref{fig:orbit_101}--\ref{fig:orbit_504}. The radial profiles display the oscillatory motion between periapsis and apoapsis, while the effective-potential plots identify the turning points through the intersections of $V_{\rm eff}(r)$ with the energy level $E^2$. The equatorial trajectories illustrate the resulting closed orbital geometries, with the arrows indicating the direction of motion.

The effect of increasing $z$ can be seen by comparing the configurations $(1,1,1)$, $(2,1,1)$, $(3,1,1)$, and $(4,1,1)$. In this sequence, $w=v=1$ are fixed, while $z$ increases from 1 to 4. The fractional contribution $v/z$ decreases accordingly, and the orbit closes only after an increasing number of radial oscillations. The resulting trajectories display increasingly elaborate arrangements of radial excursions before returning to their initial positions. In particular, the configurations with larger $z$ exhibit more radial segments in the complete closed pattern.

The influence of the whirl number $w$ is illustrated by comparing $(1,0,1)$ with $(1,1,1)$, and $(4,0,3)$ with $(4,1,3)$. In each comparison, $z$ and $v$ remain fixed while $w$ increases by one. This adds one complete azimuthal revolution to the rational ratio $q$, producing an additional winding of the trajectory. The orbit therefore becomes more tightly wound, with a larger total azimuthal advance before closure.

The role of the vertex number $v$ is illustrated by the configurations $(4,1,1)$ and $(4,1,3)$. Here, $z=4$ and $w=1$ are fixed, while $v$ increases from 1 to 3. The corresponding rational ratios change from $q=9/4$ to $q=11/4$. This modifies the fractional azimuthal advance and changes the way the radial excursions are distributed around the orbit, leading to a different vertex arrangement.

The dependence of the conserved energy on the characteristic halo scale $r_0$ is presented in Tables~\ref{tab:energy_r0_2}. We fix $r_s=2$, $L=4$, and $\rho_0=0.001$, and consider $r_0=0.9$, $1.0$, and $1.1$. The eight configurations are divided between the two tables for clarity. The results show that the orbital energy decreases as $r_0$ increases for each of the listed configurations.

At the reference value $r_0=1$, the energies of the configurations $(1,1,1)$, $(2,1,1)$, $(3,1,1)$, and $(4,1,1)$ are $0.9982462399$, $0.9980264660$, $0.9977553372$, and $0.9975219644$, respectively. Thus, for the sequence with fixed $w=v=1$, the energy decreases as $z$ increases. 

The effect of increasing the whirl number can be examined by comparing $(1,0,1)$ and $(1,1,1)$. Their energies are $0.9959588918$ and $0.9982462399$, respectively. Similarly, at $z=4$ and $v=3$, increasing $w$ from 0 to 1 changes the configuration from $(4,0,3)$ to $(4,1,3)$, and the energy increases from $0.9909574081$ to $0.9981917409$. These comparisons show that adding a complete azimuthal revolution is accompanied by an increase in the energy for the configurations considered here.

The effect of the vertex number is illustrated by comparing $(4,1,1)$ and $(4,1,3)$. At fixed $z=4$ and $w=1$, increasing $v$ from 1 to 3 raises the energy from $0.9975219644$ to $0.9981917409$. The energy also increases when comparing $(4,1,3)$ with $(4,2,1)$, although both $w$ and $v$ change in this comparison. 

\begin{table}[htbp]
\centering
\begin{tabular}{c|cccc}
\hline
$r_0$ & $(1,0,1)$ & $(1,1,1)$ & $(2,1,1)$ & $(3,1,1)$\\
\hline
0.9
& 0.9966740451
& 0.9989512115
& 0.9987332798
& 0.9984637970\\
1.0
& 0.9959588918
& 0.9982462399
& 0.9980264660
& 0.9977553372\\
1.1
& 0.9948990202
& 0.9972017667
& 0.9969791934
& 0.9967055766\\
\hline
\end{tabular}

\centering
\begin{tabular}{c|cccc}
\hline
$r_0$ & $(4,0,3)$ & $(4,1,1)$ & $(4,1,3)$ & $(4,2,1)$\\
\hline
0.9
& 0.9916811391
& 0.9982316003
& 0.9988972637
& 0.9989690074\\
1.0
& 0.9909574081
& 0.9975219644
& 0.9981917409
& 0.9982642603\\
1.1
& 0.9898845735
& 0.9964704212
& 0.9971464283
& 0.9972201298\\
\hline
\end{tabular}
\caption{Conserved energy $E$ of the rational periodic orbits for different values of the characteristic halo scale $r_0$. The parameters are fixed at $r_s=2$, $L=4$, and $\rho_0=0.001$.}
\label{tab:energy_r0_2}
\end{table}

We next examine the dependence of the orbital energy on the central density $\rho_0$, keeping $r_s=2$, $L=4$, and $r_0=1$ fixed. The results are presented in Tables~\ref{tab:energy_rho_2}, again with four configurations in each table. For all eight configurations, the energy decreases as the central density increases from $0.0008$ to $0.0012$. Although the direction of the variation is common to the considered orbits, the magnitude of the change depends on the orbital configuration. In particular, the $(4,0,3)$ configuration has a lower energy than the other configurations over the entire density range, while the remaining configurations exhibit different sensitivities to the halo density. These results demonstrate that the SFDM density affects the energy of rational periodic orbits in a manner that depends on their specific orbital structure.

\begin{table}[htbp]
\centering
\begin{tabular}{c|cccc}
\hline
$\rho_0$ & $(1,0,1)$ & $(1,1,1)$ & $(2,1,1)$ & $(3,1,1)$\\
\hline
0.0008
& 0.9963077399
& 0.9985901008
& 0.9983712318
& 0.9981009121\\
0.0010
& 0.9959588918
& 0.9982462399
& 0.9980251992
& 0.9977553376\\
0.0012
& 0.9956108539
& 0.9979032170
& 0.9976825329
& 0.9974105914\\
\hline
\end{tabular}

\centering
\begin{tabular}{c|cccc}
\hline
$\rho_0$ & $(4,0,3)$ & $(4,1,1)$ & $(4,1,3)$ & $(4,2,1)$\\
\hline
0.0008
& 0.9913104297
& 0.9978681105
& 0.9985358721
& 0.9986080109\\
0.0010
& 0.9909574073
& 0.9975219640
& 0.9981917409
& 0.9982642603\\
0.0012
& 0.9906051443
& 0.9971766424
& 0.9978484453
& 0.9979213485\\
\hline
\end{tabular}
\caption{Conserved energy $E$ of the rational periodic orbits for different values of the central density $\rho_0$. The parameters are fixed at $r_s=2$, $L=4$, and $r_0=1$.}
\label{tab:energy_rho_2}
\end{table}

We now turn to the gravitational-wave signals generated by the massive particle moving along these rational periodic trajectories. In the adopted waveform model \cite{Babak:2006uv}, the two polarization modes, $h_+$ and $h_\times$, are given by
\begin{align}
h_+(\phi)
&=
-\frac{2\mu M^2}{D_Lr(\phi)}
(1+\cos^2\iota)
\cos(2\phi+2\zeta),\\
h_\times(\phi)
&=
-\frac{4\mu M^2}{D_Lr(\phi)}
\cos\iota\,
\sin(2\phi+2\zeta),
\end{align}
where $\mu$ is the particle mass, $M$ is the black-hole mass, $D_L$ is the luminosity distance, $\iota$ is the inclination angle, and $\zeta$ is the initial phase. We adopt $\mu=10^{-6}r_s$, $D_L=200$, $\iota=\pi/2$, and $\zeta=\pi/2$. For this edge-on configuration, $\cos\iota=0$, and the cross polarization vanishes. We therefore focus on the plus polarization $h_+$. Its amplitude is proportional to $1/r(\phi)$, so it is enhanced near periapsis and suppressed near apoapsis, while the factor $\cos(2\phi+2\zeta)$ determines the oscillatory phase of the signal.

The gravitational-wave profiles associated with the nine orbital configurations are displayed in the corresponding figures as functions of the azimuthal angle $\phi$. These angular profiles trace the oscillations of $h_+$ along the orbital trajectory. The amplitude modulation reflects the radial excursions between periapsis and apoapsis, while the oscillatory pattern is associated with the azimuthal motion. 

\section{Summary and Conclusions}
In this work, we have investigated the properties of a Schwarzschild black hole surrounded by a solitonic scalar-field dark matter (SFDM) halo. By incorporating the solitonic SFDM density distribution into the Einstein field equations, we obtained a self-consistent static and spherically symmetric spacetime geometry. The resulting solution describes the gravitational effects of the black hole and its surrounding dark matter halo through the central density $\rho_0$ and the characteristic scale $r_0$. Using this geometry, we have examined several aspects of black hole physics, including null geodesics, the shadow, the instability of circular photon orbits, quasinormal modes, thermodynamic properties, and rational periodic orbits of massive particles.

We first analyzed the motion of photons and determined the radius of the unstable circular photon orbit, which governs the boundary of the black hole shadow. Our results show that the shadow radius depends sensitively on the properties of the surrounding SFDM halo. In particular, increasing the central density $\rho_0$ enlarges the shadow for a fixed characteristic scale $r_0$. The shadow also becomes larger as $r_0$ increases at fixed $\rho_0$. These behaviors are consistent with the leading-order perturbative expression, whose SFDM correction is positive and proportional to $r_0^3\rho_0$. Thus, the presence of the solitonic SFDM halo modifies the observable shadow size relative to the Schwarzschild case.

We subsequently investigated the instability of the circular photon orbit by calculating the Lyapunov exponent defined with respect to the affine parameter. This quantity characterizes the rate at which a perturbed photon trajectory deviates from the unstable circular orbit. We then employed the eikonal approximation to study the quasinormal mode frequencies. The real part of the frequencies describes the oscillation of the perturbation, whereas the imaginary part determines its damping rate. Our results indicate that the SFDM parameters affect both contributions to the quasinormal mode spectrum. In particular, increasing either $\rho_0$ or $r_0$ makes the imaginary part less negative in the parameter ranges considered, corresponding to a slower decay of the perturbation and a longer-lived redshifted ringdown signal.

We also examined the thermodynamic properties of the black hole in the presence of the solitonic SFDM halo. Starting from the first law of black hole thermodynamics, we obtained the Hawking temperature and studied its dependence on the horizon radius and the halo parameters. The entropy retains the usual area-law form, while the temperature exhibits nontrivial behavior as the SFDM parameters vary. In particular, the temperature profiles can possess extrema, indicating the existence of distinct thermodynamic branches. The corresponding heat capacity diverges at the extremum of the temperature, signaling possible phase transitions between these branches. We further analyzed the Gibbs free energy and its derivatives to characterize the associated critical behavior. At a temperature extremum with nonzero Hawking temperature, the Gibbs free energy and its first derivative remain finite, whereas its second derivative diverges together with the heat capacity. These features are consistent with the behavior expected for second-order phase transitions induced by the SFDM environment.

Finally, we investigated rational periodic orbits of massive particles moving around the black hole. These orbits are characterized by the integers $(z,w,v)$, which determine the number of radial oscillations, additional azimuthal revolutions, and the vertex structure of the closed trajectory, respectively. By imposing the rationality condition on the azimuthal advance, we constructed nine representative orbital configurations and examined their corresponding trajectories. The results demonstrate how different combinations of $(z,w,v)$ produce distinct orbital structures, including configurations with pronounced zoom--whirl behavior. We also calculated the orbital energies for eight configurations while varying $\rho_0$ and $r_0$. For all the configurations considered in the tables, the orbital energy decreases as either the central density or the characteristic scale increases over the parameter ranges studied. In addition, we evaluated the associated gravitational-wave polarizations. For the edge-on configuration considered here, the cross polarization vanishes, while the plus polarization exhibits a characteristic modulation determined by the radial motion of the particle, with its amplitude enhanced near periapsis and reduced near apoapsis.

Overall, our results show that a solitonic SFDM halo can modify the spacetime geometry and leave distinguishable effects on the shadow, photon-orbit instability, quasinormal mode spectrum, black hole thermodynamics, and periodic motion of massive particles. These findings provide a unified description of several strong-gravity phenomena in a black hole surrounded by a solitonic SFDM environment and may help clarify how the properties of a dark matter halo influence observable signatures of black holes.

\section{Rational Periodic Orbit Profile} \label{picture}

\clearpage

\bibliography{sn-bibliography}


\end{document}